\documentclass[default]{aastex701}
\usepackage{amsmath}
\usepackage{pifont}
\usepackage{array}
\usepackage{newunicodechar}
\usepackage{textcomp}

\AtBeginDocument{}

\DeclareRobustCommand{\okina}{%
  \raisebox{\dimexpr\fontcharht\font`A-\height}{%
    \scalebox{0.8}{`}%
  }%
}
\newunicodechar{ʻ}{\okina}

\newcommand{\cmark}{\textcolor{green}{\ding{51}}} 
\newcommand{\xmark}{\textcolor{lightgray}{\ding{55}}} 

\newcommand{\knscorer}{{\tt KilonovaSCORER}}

\newcommand{\distscore}{S_{\rm dist}}
\newcommand{\gwdist}{\overline{D_{\rm GW}}}
\newcommand{\gwsig}{\sigma_{\rm GW}}
\newcommand{\canddist}{\overline{D_{\rm C}}}
\newcommand{\candsig}{\sigma_{\rm C}}
\newcommand{\candsigpos}{\sigma_{\rm C}^{+}}
\newcommand{\candsigneg}{\sigma_{\rm C}^{-}}
\newcommand{\candsigeff}{\sigma_{\rm C}^{\rm eff}}

\defcitealias{franz_optimizing_2025}{F25}
\def\franz25{\citetalias{franz_optimizing_2025}}

\defcitealias{vieira_search_2026}{V26}
\def\vieira26{\citetalias{vieira_search_2026}}

\begin{document}

\title{The Multimessenger Treasure TROVE: A Community Tool for Quantitative, Real-time Vetting of Candidate Counterparts}

\newcommand{\LCO}{\affiliation{Las Cumbres Observatory, 6740 Cortona Drive, Suite 102, Goleta, CA 93117-5575, USA}}
\newcommand{\UCSB}{\affiliation{Department of Physics, University of California, Santa Barbara, CA 93106-9530, USA}}
\newcommand{\KITP}{\affiliation{Kavli Institute for Theoretical Physics, University of California, Santa Barbara, CA 93106-4030, USA}}
\newcommand{\UCD}{\affiliation{Department of Physics, University of California, 1 Shields Avenue, Davis, CA 95616-5270, USA}}
\newcommand{\WIS}{\affiliation{Department of Particle Physics and Astrophysics, Weizmann Institute of Science, 76100 Rehovot, Israel}}
\newcommand{\OKC}{\affiliation{Oskar Klein Centre, Department of Astronomy, Stockholm University, Albanova University Centre, SE-106 91 Stockholm, Sweden}}
\newcommand{\OAPD}{\affiliation{INAF-Osservatorio Astronomico di Padova, Vicolo dell'Osservatorio 5, I-35122 Padova, Italy}}
\newcommand{\Caltech}{\affiliation{Cahill Center for Astronomy and Astrophysics, California Institute of Technology, Mail Code 249-17, Pasadena, CA 91125, USA}}
\newcommand{\GSFC}{\affiliation{Astrophysics Science Division, NASA Goddard Space Flight Center, Mail Code 661, Greenbelt, MD 20771, USA}}
\newcommand{\UMD}{\affiliation{Joint Space-Science Institute, University of Maryland, College Park, MD 20742, USA}}
\newcommand{\UCB}{\affiliation{Department of Astronomy, University of California, Berkeley, CA 94720-3411, USA}}
\newcommand{\TTU}{\affiliation{Department of Physics, Texas Tech University, Box 41051, Lubbock, TX 79409-1051, USA}}
\newcommand{\STScI}{\affiliation{Space Telescope Science Institute, 3700 San Martin Drive, Baltimore, MD 21218, USA}}
\newcommand{\UT}{\affiliation{Department of Astronomy, The University of Texas at Austin, 2515 Speedway, Stop C1400, Austin, TX 78712, USA}}
\newcommand{\IoA}{\affiliation{Institute of Astronomy, University of Cambridge, Madingley Road, Cambridge CB3 0HA, UK}}
\newcommand{\QUB}{\affiliation{Astrophysics Research Centre, School of Mathematics and Physics, Queen's University Belfast, Belfast BT7 1NN, UK}}
\newcommand{\IPAC}{\affiliation{Spitzer Science Center, California Institute of Technology, Pasadena, CA 91125, USA}}
\newcommand{\JPL}{\affiliation{Jet Propulsion Laboratory, California Institute of Technology, 4800 Oak Grove Dr, Pasadena, CA 91109, USA}}
\newcommand{\Southampton}{\affiliation{Department of Physics and Astronomy, University of Southampton, Southampton SO17 1BJ, UK}}
\newcommand{\LANL}{\affiliation{Space and Remote Sensing, MS B244, Los Alamos National Laboratory, Los Alamos, NM 87545, USA}}
\newcommand{\Tsinghua}{\affiliation{Physics Department and Tsinghua Center for Astrophysics, Tsinghua University, Beijing, 100084, People's Republic of China}}
\newcommand{\NAOC}{\affiliation{National Astronomical Observatory of China, Chinese Academy of Sciences, Beijing, 100012, People's Republic of China}}
\newcommand{\Itagaki}{\affiliation{Itagaki Astronomical Observatory, Yamagata 990-2492, Japan}}
\newcommand{\Einstein}{\altaffiliation{Einstein Fellow}}
\newcommand{\Hubble}{\altaffiliation{Hubble Fellow}}
\newcommand{\CfA}{\affiliation{Center for Astrophysics \textbar{} Harvard \& Smithsonian, 60 Garden Street, Cambridge, MA 02138-1516, USA}}
\newcommand{\UA}{\affiliation{Department of Astronomy and Steward Observatory, University of Arizona, 933 North Cherry Avenue, Tucson, AZ 85721-0065, USA}}
\newcommand{\MPA}{\affiliation{Max-Planck-Institut f\"ur Astrophysik, Karl-Schwarzschild-Stra\ss e 1, D-85748 Garching, Germany}}
\newcommand{\MPIfR}{\affiliation{Max-Planck-Institut f\"ur Radioastronomie, Auf dem H\"ugel 69, 53121 Bonn, Germany}}
\newcommand{\DSFP}{\altaffiliation{LSST-DA Data Science Fellow}}
\newcommand{\catalyst}{\altaffiliation{LSST-DA Catalyst Fellow}}
\newcommand{\HCO}{\affiliation{Harvard College Observatory, 60 Garden Street, Cambridge, MA 02138-1516, USA}}
\newcommand{\Carnegie}{\affiliation{Observatories of the Carnegie Institute for Science, 813 Santa Barbara Street, Pasadena, CA 91101-1232, USA}}
\newcommand{\TAU}{\affiliation{School of Physics and Astronomy, Tel Aviv University, Tel Aviv 69978, Israel}}
\newcommand{\Edinburgh}{\affiliation{Institute for Astronomy, University of Edinburgh, Royal Observatory, Blackford Hill EH9 3HJ, UK}}
\newcommand{\Birmingham}{\affiliation{Birmingham Institute for Gravitational Wave Astronomy and School of Physics and Astronomy, University of Birmingham, Birmingham B15 2TT, UK}}
\newcommand{\CIERA}{\affiliation{Center for Interdisciplinary Exploration and Research in Astrophysics, Northwestern University, 1800 Sherman Ave., 8th Floor, Evanston, IL 60201, USA}}
\newcommand{\Bath}{\affiliation{Department of Physics, University of Bath, Claverton Down, Bath BA2 7AY, UK}}
\newcommand{\CTIO}{\affiliation{Cerro Tololo Inter-American Observatory, National Optical Astronomy Observatory, Casilla 603, La Serena, Chile}}
\newcommand{\Potsdam}{\affiliation{Institut f\"ur Physik und Astronomie, Universit\"at Potsdam, Haus 28, Karl-Liebknecht-Str. 24/25, D-14476 Potsdam-Golm, Germany}}
\newcommand{\INPE}{\affiliation{Instituto Nacional de Pesquisas Espaciais, Avenida dos Astronautas 1758, 12227-010, S\~ao Jos\'e dos Campos -- SP, Brazil}}
\newcommand{\UNC}{\affiliation{Department of Physics and Astronomy, University of North Carolina, 120 East Cameron Avenue, Chapel Hill, NC 27599, USA}}
\newcommand{\Ohio}{\affiliation{Astrophysical Institute, Department of Physics and Astronomy, 251B Clippinger Lab, Ohio University, Athens, OH 45701-2942, USA}}
\newcommand{\AAS}{\affiliation{American Astronomical Society, 1667 K~Street NW, Suite 800, Washington, DC 20006-1681, USA}}
\newcommand{\MMT}{\affiliation{MMT and Steward Observatories, University of Arizona, 933 North Cherry Avenue, Tucson, AZ 85721-0065, USA}}
\newcommand{\Geneva}{\affiliation{ISDC, Department of Astronomy, University of Geneva, Chemin d'\'Ecogia, 16 CH-1290 Versoix, Switzerland}}
\newcommand{\Steward}{\affiliation{Steward Observatory, University of Arizona, 933 North Cherry Avenue, Tucson, AZ 85721, USA}}
\newcommand{\Leiden}{\affiliation{Leiden Observatory, Leiden University, PO Box 9513, 2300 RA Leiden, The Netherlands}}
\newcommand{\PSU}{\affiliation{Department of Astronomy \& Astrophysics, The Pennsylvania State University, University Park, PA 16802, USA}}
\newcommand{\PSUa}{\affiliation{Department of Astronomy \& Astrophysics, The Pennsylvania State University, University Park, PA 16802, USA}}
\newcommand{\PSUb}{\affiliation{Institute for Computational \& Data Sciences, The Pennsylvania State University, University Park, PA 16802, USA}}
\newcommand{\PSUc}{\affiliation{Institute for Gravitation and the Cosmos, The Pennsylvania State University, University Park, PA 16802, USA}}
\newcommand{\IAIFI}{\affiliation{The NSF AI Institute for Artificial Intelligence and Fundamental Interactions, USA}}
\newcommand{\JHU}{\affiliation{William H. Miller III Department of Physics \& Astronomy, Johns Hopkins University, 3400 N Charles St, Baltimore, MD 21218, USA}}
\newcommand{\Utah}{\affiliation{Department of Physics \& Astronomy, University of Utah, Salt Lake City, UT 84112, USA}}
\newcommand{\UIUC}{\affiliation{Department of Astronomy, University of Illinois, 1002 W. Green St., Urbana, IL 61801, USA}}
\newcommand{\Maryland}{\affiliation{Department of Astronomy, University of Maryland, College Park, MD 20742-2421, USA}}
\newcommand{\keck}{\affiliation{W.~M.~Keck Observatory, 65-1120 M\=amalahoa Highway, Kamuela, HI 96y43-8431, USA}}
\newcommand{\cbpf}{\affiliation{Laboratório de Inteligência Artificial, Centro Brasileiro de Pesquisas Físicas, Rua Dr. Xavier Sigaud 150, CEP 22290-180, Rio de Janeiro, RJ, Brazil}}
\newcommand{\UFRJ}{\affiliation{Instituto de Física, Universidade Federal do Rio de Janeiro (UFRJ), Caixa Postal 68528, 21941-972 Rio de Janeiro, Brazil}}
\newcommand{\Monash}{\affiliation{School of Physics and Astronomy, Monash University, Clayton, Victoria 3800, Australia}}
\newcommand{\UCSD}{\affiliation{Department of Astronomy \& Astrophysics, University of California, San Diego, 9500 Gilman Drive, MC 0424, La Jolla, CA 92093-0424, USA}}
\newcommand{\berkeley}{\affiliation{Department of Astronomy, University of California, Berkeley, CA 94720-3411, USA}}
\newcommand{\OzGrav}{\affiliation{OzGrav: The ARC Centre of Excellence for Gravitational Wave Discovery, Clayton, Victoria 3800, Australia}}
\newcommand{\NUPA}{\affiliation{Department of Physics and Astronomy, Northwestern University, 2145 Sheridan Road, Evanston, IL 60208, USA}}
\newcommand{\IfA}{\affiliation{Institute for Astronomy, University of Hawai\okina i, 2680 Woodlawn Drive, Honolulu, HI 96822, USA}}
\newcommand{\Schmidt}{\affiliation{Astrophysics \& Space Center, Schmidt Sciences, Baltimore, MD, USA}}
\newcommand{\DAS}{\affiliation{Departamento de Astronomia (DAS), Universidad de Chile, Camino el Observatorio 1515, Las Condes, Santiago, Chile}}
\newcommand{\IDIA}{\affiliation{Data and Artificial Intelligence Initiative (IDIA), Faculty of Physical and Mathematical Sciences, Universidad de Chile, Santiago, Chile}}
\newcommand{\Minnesota}{\affiliation{School of Physics and Astronomy, University of Minnesota, Minneapolis, MN 55455, USA}}
\newcommand{\Queens}{\affiliation{Department of Physics, Engineering Physics and Astronomy, Queen's University, 64 Bader Lane, Kingston, ON K7L 2E1, Canada}}
\newcommand{\Spitzer}{\affiliation{Spitzer Science Center, California Institute of Technology, Pasadena, CA 91125, USA}}
\newcommand{\MPIA}{\affiliation{Max-Planck-Institut f\"ur Astronomie, K\"onigstuhl 17, 69117 Heidelberg, Germany}}
\author[orcid=0000-0003-4537-3575, gname=Noah, sname=Franz]{Noah Franz}
\email[show]{nfranz@arizona.edu}
\altaffiliation{NSF Graduate Research Fellow}
\UA

\author[0000-0001-7815-7604, gname=Nicholas, sname=Vieira]{Nicholas Vieira}
\email{nicholas.vieira@northwestern.edu}
\CIERA

\author[0000-0002-0832-2974, gname=Griffin, sname=Hosseinzadeh]{Griffin Hosseinzadeh}
\email{ghosseinzadeh@ucsd.edu}
\UCSD

\author[gname=Shivam, sname=Panda, orcid=0009-0000-5597-998X]{Shivam Panda}
\email{shivam.panda@univ.ox.ac.uk}
\CIERA
\NUPA

\author[0000-0002-5740-7747, gname=Charles, sname=Kilpatrick]{Charles~D.~Kilpatrick}
\email{ckilpatrick@northwestern.edu}
\CIERA

\author[0000-0003-4102-380X, gname=David, sname=Sand]{David J. Sand}
\email{dsand@arizona.edu}
\UA

\author[0000-0002-7374-935X, gname=Wen-fai, sname=Fong]{Wen-fai Fong}
\email{wfong@northwestern.edu}
\CIERA
\NUPA

\author[0000-0002-8297-2473, gname=Kate, sname=Alexander]{Kate D. Alexander}
\email{kdalexander@arizona.edu}
\UA

\author[0000-0002-4924-444X, gname=Azalee, sname=Bostroem]{K. Azalee Bostroem}
\email{bostroem@arizona.edu}
\Spitzer

\author[0000-0001-8833-474X, gname=Phelipe, sname=Darc]{Phelipe Darc}
\email{phelipedarc@gmail.com}
\cbpf

\author[gname=Bernard, sname=Leal, orcid=0009-0008-6920-2053]{Bernard Leal}
\email{beleal@arizona.edu}
\UA

\author[orcid=0009-0006-0647-636X, gname=Phillip, sname=Noel]{Phillip Noel}
\email{phillipnoel@arizona.edu}
\UA

\author[0000-0001-8340-3486, gname=Kerry, sname=Paterson]{Kerry Paterson}
\email{paterson@mpia.de}
\MPIA

\author[orcid=0000-0002-0744-0047, gname=Jeniveve, sname=Pearson]{Jeniveve Pearson}
\email{jenivevepearson@arizona.edu}
\UCSD

\author[0000-0002-9267-6213, gname=Jillian, sname=Rastinejad]{Jillian Rastinejad}
\email{jcrastin@umd.edu}
\altaffiliation{NHFP Einstein Fellow}
\Maryland

\author[0000-0003-4175-4960, gname=Conor, sname=Ransome]{Conor Ransome}
\email{cransome@arizona.edu}
\UA

\author[0000-0002-7352-7845, gname=Aravind, sname=Ravi]{Aravind~P.~Ravi}
\email{aravindpr@arizona.edu}
\UA

\author[0000-0002-4022-1874, gname=Manisha, sname=Shrestha]{Manisha Shrestha}
\email{manisha.shrestha@monash.edu}
\Monash\OzGrav

\author[0000-0001-8073-8731, gname=Bhagya, sname=Subrayan]{Bhagya Subrayan}
\email{bsubrayan@arizona.edu}
\UA

\author[0000-0002-0025-3601, gname=Maia, sname=Williams]{Maia Williams}
\email{maiawilliams2030@u.northwestern.edu}
\CIERA
\NUPA

\author[0000-0002-8262-2924, gname=Michael, sname=Coughlin]{Michael W. Coughlin}
\email{cough052@umn.edu}
\Minnesota

\author[0000-0003-4263-2228, gname=David, sname=Coulter]{David Coulter}
\email{dcoulter@stsci.edu}
\JHU
\STScI

\author[0009-0007-4271-6444, gname=Hemanth, sname=Bommireddy]{Hemanth Bommireddy}
\email{hemanth.bommireddy195@gmail.com}
\DAS
\IDIA

\author[0000-0003-3953-9532, gname=Willem, sname=Hoogendam]{Willem~B.~Hoogendam}
\altaffiliation{NSF Graduate Research Fellow}
\IfA
\email{willemh@hawaii.edu}  

\author[0009-0007-9351-675X, gname=Adam, sname=Smith]{Adam~J.~Smith}
\email{adamjsmith314@gmail.com}
\QUB

\author[0000-0002-0956-7949, gname=Kristine, sname=Spekkens]{Kristine Spekkens}
\email{kristine.spekkens@queensu.ca}
\Queens

\author[0000-0003-2732-4956, gname=Samuel, sname=Wyatt]{Samuel D. Wyatt}
\email{swyatt@schmidtsciences.org}
\Schmidt

\begin{abstract}
A combination of low event rates, incomplete searches of localization volumes, and sparse follow-up of viable candidates has contributed to a $\sim$decade-long drought in joint gravitational wave (GW)-electromagnetic (EM) counterpart detection. To empower the community to more effectively use limited follow-up resources, we introduce the multimessenger Tool for Rapid Object Vetting and Examination (TROVE). TROVE is a public and open-source platform, accessible through a web interface and application programming interface (API), that automatically vets and ranks all public candidate EM counterparts to GWs from binary neutron star (BNS), neutron star-black hole (NSBH), binary black hole (BBH), and subsolar mass (SSM) mergers. TROVE consolidates candidates' data from public survey alert streams, forced photometry servers, and static catalogs of potential host galaxies and contaminants. It then vets and ranks candidates by assigning a score ($0\rightarrow1$) based on their 3D position in the GW localization volume, association with contaminants, and photometric behavior. TROVE thus provides a real-time and evolving ranked list of candidate counterparts that merit follow-up. Through testing of TROVE on BNS and NSBH GW events, we find that both real and simulated kilonovae are consistently ranked in the top decile of candidates for a given GW event, demonstrating the credibility of the current algorithms. Beyond candidate GW counterparts, TROVE can also be used for a wide variety of other transient science, as it automatically collates public information for all transients reported to the Transient Name Server in real time. TROVE is publicly available at \href{https://trove.as.arizona.edu}{trove.as.arizona.edu}.
\end{abstract}


\section{Introduction}\label{sec:intro}
The relatively infant field of multimessenger astrophysics (MMA) has the opportunity to provide a wealth of information about the Universe. In particular, the tightest constraints on physical models come from the association of multiple messengers with a single event, e.g., the identification of an electromagnetic (EM) counterpart to a source of gravitational waves (GWs), neutrinos, and/or other high-energy particles. For example, the identification of the kilonova (KN) AT\,2017gfo and short gamma-ray burst (GRB) GRB\,170817A following GW\,170817 \citep{ligo_scientific_collaboration_and_virgo_collaboration_gw170817_2017} provided tight constraints on $r$-process nucleosynthesis \citep[e.g.,][]{arcavi_optical_2017, cowperthwaite_electromagnetic_2017, tanvir_emergence_2017, drout_light_2017, kasliwal_illuminating_2017, kilpatrick_electromagnetic_2017, smartt_kilonova_2017, shappee_early_2017}, the Hubble constant \citep[e.g.,][]{abbott_gravitational-wave_2017, di_valentino_first_2018}, and the neutron star equation of state \citep[e.g.,][]{the_ligo_scientific_collaboration_and_the_virgo_collaboration_gw170817_2018, radice_gw170817_2018}. Similarly, the identification of the blazar TXS\,0506+056 as a source of high-energy astrophysical neutrinos constrained the physical processes required to produce high-energy particles in relativistic jets \citep{icecube_collaboration_neutrino_2018, padovani_dissecting_2018}.

Recently, the International GW Network (IGWN) concluded its fourth observing run (O4), during which it identified 254 new significant GW signals \citep{gracedb_o4_2026}, increasing the total number of events to more than 300 \citep{lvk_gwtc50_2026}. The GW frequencies that IGWN is sensitive to allow it to detect four types of merger events: (1) low-mass ($\sim$$1-100~M_{\odot}$) binary black hole (BBH) mergers, (2) neutron star-black hole (NSBH) mergers, (3) binary neutron star (BNS) mergers, and (4) sub-solar mass (SSM) merger events. To enable prompt EM follow-up, when the IGWN detects a new GW event, it rapidly distributes an Open Public Alert (OPA) to the community with information on their observation, including a three-dimensional localization \citep{singer_rapid_2016, abbott_prospects_2020}. 

The approach to follow up in O4 and beyond follows a standard playbook (summarized in the left column of \autoref{fig:infrastructure-overview}): after a new GW event is reported, the community searches with X-ray/gamma-ray, optical, and radio telescopes by surveying the localization region of the GW event to find new transients spatially and temporally consistent with the GW event. Depending on the field of view of the survey, search strategies typically involve tiling as much of the 2D localization region as possible \citep[e.g.,][]{coughlin_growth_2019, coughlin_implications_2020, ahumada_searching_2024, ahumada_ligovirgokagra_2025} and/or targeting galaxies within the localization volume \citep[e.g.,][]{gehrels_galaxy_2016, arcavi_optical_2017-1, yang_optical_2019, kilpatrick_gravity_2021, coulter_gravity_2025, coulter_teglon_2026}. New transients are reported to the community via the Transient Name Server (TNS), the General Coordinates Network (GCN), and telescope/broker alert streams (ANTARES, \citealt{matheson_antares_2021}; Lasair, \citealt{williams_enabling_2024}; ALeRCE, \citealt{forster_automatic_2021}; FINK, \citealt{moller_fink_2021}; AMPEL, \citealt{nordin_transient_2019}; BOOM/Babamul, \citealt{jegou_du_laz_boom_2026}). The community then employs various tools within their Target and Observation Management platforms (TOMs/Marshalls; e.g., \citealt{hosseinzadeh_saguaro_2024, walt_skyportal_2019, coughlin_data_2023, coulter_yse-pz_2023, Howell_2017, kasliwal_growth_2019, soraisam_goats_2026}) to filter these alerts for EM emission, or other multi-messenger signals, consistent with a counterpart and, if one is found, triggers spectroscopic and multi-wavelength follow-up\footnote{We refer the reader to \citet{sand_nearby_2026} for a more detailed discussion of the time domain and MMA infrastructure landscape.}.

Despite a $\sim$decade of searching, the community has failed to identify a second definitive EM counterpart to a GW source. There are numerous reasons for this, including the possibility that GW events with EM counterparts are intrinsically rare \citep[constraints on the BNS and NSBH merger rates are already intrinsically low: $5.1-154.7\,{\rm Gpc^{-3}\,yr^{-1}}$ and $6.7-32.8 \,{\rm Gpc^{-3}\,yr^{-1}}$, respectively;][]{the_ligo_scientific_collaboration_gwtc-50_2026} or that, in many cases, searches fail to cover the entire localization volume \citep[e.g.,][]{keinan_potential_2025, paek_2_2026}. The latter of these has already been partially addressed by public infrastructure (e.g., TreasureMap, \citealt{wyatt_gravitational_2020}; {\tt Teglon}, \citealt{coulter_teglon_2026}) and upcoming, deeper all-sky surveys \citep[e.g., the Vera C. Rubin Observatory's Legacy Survey of Space and Time, LSST;][]{ivezic19_LSST}. In this work, we focus on a third possibility: {\it the community has discovered EM counterparts but did not select them for follow-up due to a combination of the high discovery rate of unrelated transients and a suboptimal allocation of follow-up resources}. 

Ideally, every plausible candidate within the GW localization would receive spectroscopic and multi-wavelength follow-up. However, there are typically tens to hundreds of transients discovered within a localization area, making it impossible to follow up every candidate with available telescope resources, and requiring the community to select only some candidates for further observations. Selecting candidates that receive follow-up is non-trivial, especially as we only have one well-observed kilonova counterpart following a GW event, and many transients act as convincing impostors (e.g., SNe IIb, \citealt{barna_iib_2025}), initially behaving like kilonovae but later evolving away from expectations. However, the problem of limited telescope time is only exacerbated when valuable follow-up resources are used on candidates that could have been ruled out in real time by thorough vetting of the source. For example, \citet{rastinejad_systematic_2022} found that by following a systematic vetting procedure, the community would have been able to automatically rule out $\sim 65\%$ of candidate EM counterparts that received follow-up during the third IGWN observing run (O3). In particular, by identifying a host galaxy to estimate the distances to transients, \citet{rastinejad_systematic_2022} found that $\approx 31\%$ of the candidates that were followed up were outside the final localization volume, due to a combination of localization map changes and unnecessary follow-up. 

The community generally recognizes the need for these vetting algorithms and, in preparation for O4, many groups independently implemented vetting procedures to prevent unnecessary follow-up of implausible candidates \citep[e.g.,][]{coughlin_data_2023, hosseinzadeh_saguaro_2024, santos_s-plus_2024, ahumada_searching_2024}. Even more, \citet{ackley_localization_2025} found that a Bayesian candidate ranking framework based on this vetting is successful at recovering AT\,2017gfo from a list of candidate counterparts. However, these vetting algorithms remain inconsistently implemented throughout the community and confined to different groups, reducing community-wide communication and unintentionally excluding those with access to essential follow-up resources. This is likely due to the computational power necessary for automated vetting, including (1) the fast servers and algorithms to analyze the candidates in real time and (2) the $\sim10$s of terabytes of storage required for hosting static catalogs (e.g., galaxy redshift catalogs, AGN catalogs, stellar catalogs, etc.). Moreover, selecting which candidates to follow up is an inherently dynamic decision, influenced by rapid changes in information, such as shifts in GW localization maps, availability of follow-up resources, and/or new observations collected nightly on transients that render them better or worse candidates. The pace of information makes it difficult for current communication systems to handle. To further complicate this problem, the number of candidate counterparts will explode by multiple orders of magnitude with the advent of LSST \citep{ivezic19_LSST, andreoni22_VRO_ToO, bianco22_Rubin_LSST}. In turn, this will further limit participation in candidate vetting to groups with the existing computational power and/or the financial resources required. {\it Public} infrastructure that follows an automated procedure for vetting transients {\it in real time}, with quantitative and traceable decision-making, is essential for identifying the most promising EM counterparts for follow-up during the next IGWN observing run, and beyond. 

In this work, we present the Tool for Rapid Object Vetting and Examination (TROVE), an open source, publicly available platform for automated, real-time transient vetting. In this initial release of TROVE, we focus on a novel and comprehensive algorithm for vetting candidate EM counterparts to GW events. In particular, we employ a combination of time-variable (e.g., new candidates, photometry, classifications, host-galaxy redshifts, etc.) and static (e.g., host-galaxy catalogs, stellar catalogs, etc.) information to ensure promising candidates are rapidly brought to the attention of the community, while poor candidates are discounted and do not receive additional follow-up. TROVE does this by producing a ranked list of candidate counterparts, where each candidate's score quantifies its consistency with some EM counterpart model (a KN, stripped-envelope SN, or BBH-induced active galactic nuclei flare). Those scores are the product of subscores based on automated vetting results (e.g., a comparison of the candidate distance to the GW distance). Subscores may in turn depend on multiple score factors, e.g., the photometry subscore depends on estimated luminosities, rise times, and decay rates. In \citet{franz_optimizing_2025} (hereafter \franz25) and \citet{vieira_search_2026} (hereafter \vieira26), we discuss an initial implementation of the algorithms used for BNS/NSBH and SSM follow-up, respectively, applied to GW events. Here, we update those algorithms, provide more details on the TROVE infrastructure, and present a method for BBH candidate vetting. 

This paper is organized as follows. In \autoref{sec:em-counterparts} we discuss the potential EM counterparts associated with the GW signals to which the IGWN is sensitive. In \autoref{sec:infrastructure-overview} we provide an overview of the TROVE infrastructure, including the database, web application, and application programming interface (API). In \autoref{sec:methods}, we describe our novel methods for quantifying the individual subscores that are used to compute a total score for each candidate. In \autoref{sec:scoring} we describe how we combine these subscores for different types of GW events. In \autoref{sec:historical-events} we discuss our benchmarking of the vetting runtime and validation of TROVE on historical GW events, including the results of injection tests. Finally, we summarize and discuss future directions in \autoref{sec:conclusions}. 

Throughout TROVE, we assume a flat $\Lambda {\rm CDM}$ cosmology with ${\rm H_0 = 69.6 ~km~s^{-1}~Mpc^{-1}}$ \citep{freedman_calibration_2020}. All of the TROVE software is open source and publicly available on GitHub\footnote{\url{https://github.com/astro-trove}} and Zenodo \citep{franz_candidate_vetting_2026, franz_trove-mpc_2026, franz_tool_2026}.

\section{Expected EM Counterparts}\label{sec:em-counterparts}
Selecting promising candidate counterparts following a GW event requires comparison with the confirmed and theoretically predicted EM counterparts. For the initial release of TROVE, we consider BNS, NSBH, BBH, and SSM GW events. We briefly describe the expected and theorized EM counterparts below. 

For a BNS or NSBH merger, the brightest expected EM counterpart depends on both the viewing angle and the wavelengths observed. After the merger, a relativistic jet may be launched, producing a short-duration gamma-ray burst (GRB) and a multi-wavelength, synchrotron afterglow \citep{fong_decade_2015}. This afterglow component is expected to dominate the multi-wavelength emission at on-axis (e.g., close to the axis of the jet) or nearly on-axis viewing angles \citep{paczynski_gamma-ray_1986, eichler_nucleosynthesis_1989, li_transient_1998, kulkarni_modeling_2005, metzger_electromagnetic_2010, metzger_what_2012}. In cases of a faint jet or at viewing angles oriented away from the jet axis, the ultraviolet (UV)/optical/infrared (IR) may instead be dominated by KN emission, the faint and fast-fading transient powered by the radioactive decay of $r$-process elements produced during the merger \citep{li_transient_1998}. The discovery of KNe following GRBs (predominantly short GRBs, but see \citealt{levan_gamma-ray_2026}) helped to form a strong connection between KNe and GRBs \citep[e.g.,][]{berger_r-process_2013, tanvir_kilonova_2013, jin_macronova_2016, gompertz_diversity_2018, troja_luminous_2018, lamb_short_2019, troja_nearby_2022, rastinejad_kilonova_2022, yang_long-duration_2022, yang_lanthanide-rich_2024, levan_heavy-element_2024}. The association of the KN AT\,2017gfo and the short GRB\,170817A with BNS merger GW\,170817 provided the first direct evidence of this physical origin through a multimessenger connection \citep[e.g.,][]{savchenko_integral_2017, goldstein_ordinary_2017, arcavi_optical_2017, coulter_swope_2017, lipunov_master_2017, smartt_kilonova_2017, soares-santos_electromagnetic_2017, tanvir_emergence_2017, valenti_discovery_2017}. 

A GRB afterglow will dominate the optical emission over a KN when the jet is at an on-axis, or near-on-axis, viewing angle \citep[e.g.,][]{zhu_kilonova_2022}. Since this viewing angle is rare, and because in this case the community will likely identify a coincident high-energy transient, at this time we choose not to replicate existing automated or semi-automated GRB afterglow searches \citep[e.g.,][]{akerlof_rotse-iii_2003, guidorzi_automatic_2006, singer_discovery_2013, singer_needle_2015, andreoni_fast-transient_2021, mong_searching_2021, ahumada_search_2022}. Rather, we only vet candidate optical counterparts to BNS/NSBH mergers against KNe models. Future TROVE development could also introduce additional scoring methods for searching for afterglows in GRB localizations, which can be directly applied to GW events as well. 

The prospects for BBH mergers to produce observable EM counterparts are more uncertain, as none have been definitively observed. Following a BBH merger, there is typically not expected to be an EM counterpart, unless the merger occurs in a gas-rich environment, such as the disk of an active galactic nucleus \citep[AGN; e.g.,][]{mckernan_ram-pressure_2019, tagawa_shock_2024, rodriguez-ramirez_optical_2024, rodriguez-ramirez_optical_2025}. \citet{graham_candidate_2020} present a potential AGN flare that could be an EM counterpart to the BBH merger GW\,190521, although this association remains uncertain \citep{ashton_current_2021}.

SSM events have many hypothesized progenitor pathways, as the explanation for the production of subsolar-mass neutron stars and/or black holes has proven challenging \citep{nomoto1991_accr-induced-WD-collapse, suwa18_SNe_lightNSs, muller25_SNe_lightestNS}. The proposed progenitor models include a primordial binary black hole (pBBH) merger \citep[e.g.,][]{raidal_gravitational_2017}, a primordial black hole-neutron star (pBHNS) merger \citep{fuller_primordial_2017}, a superkilonova \citep[super-KN, ][]{siegel_super-kilonovae_2022}, and a KN embedded in a supernova \citep[SN; KN-in-SN, ][]{metzger_fragmentation_2024}. In the pBHNS merger scenario, we may expect to detect KN-like emission \citep{fuller_primordial_2017}. In the super-KN and KN-in-SN models, low-mass neutron stars form via disk fragmentation following the collapse of a massive star, making the expected EM counterpart a stripped-envelope SN. Some works claim the possible discovery of KNe-in-SNe following SSM GW events (S250818k, \citealt{kasliwal_ztf25abjmnps_2025}; S251112cm, \citealt{hall_electromagnetic_2026}), although these GW events have poor/high false alarm rates (FAR=1/170 days for S250818k and FAR=1/6.2 yrs for S251112cm) and the association of the claimed counterparts to the GW candidate events are widely disputed (S250818k, \citealt{gillanders_pan-starrs_2025, franz_optimizing_2025, yang_at2025ulz_2025, oconnor_at2025ulz_2025, ackley_engrave_2026}; S251112cm, \citealt{vieira_search_2026, liu_wfst_2026}). There are other works on S250818k that remain more agnostic to the interpretation of SN\,2025ulz \citep{hall_at2025ulz_2025, hall_at2025ulz_2026, odwyer_identification_2026}.

\section{Infrastructure Overview}\label{sec:infrastructure-overview}

\begin{figure*}
    \centering
    \includegraphics[width=\linewidth]{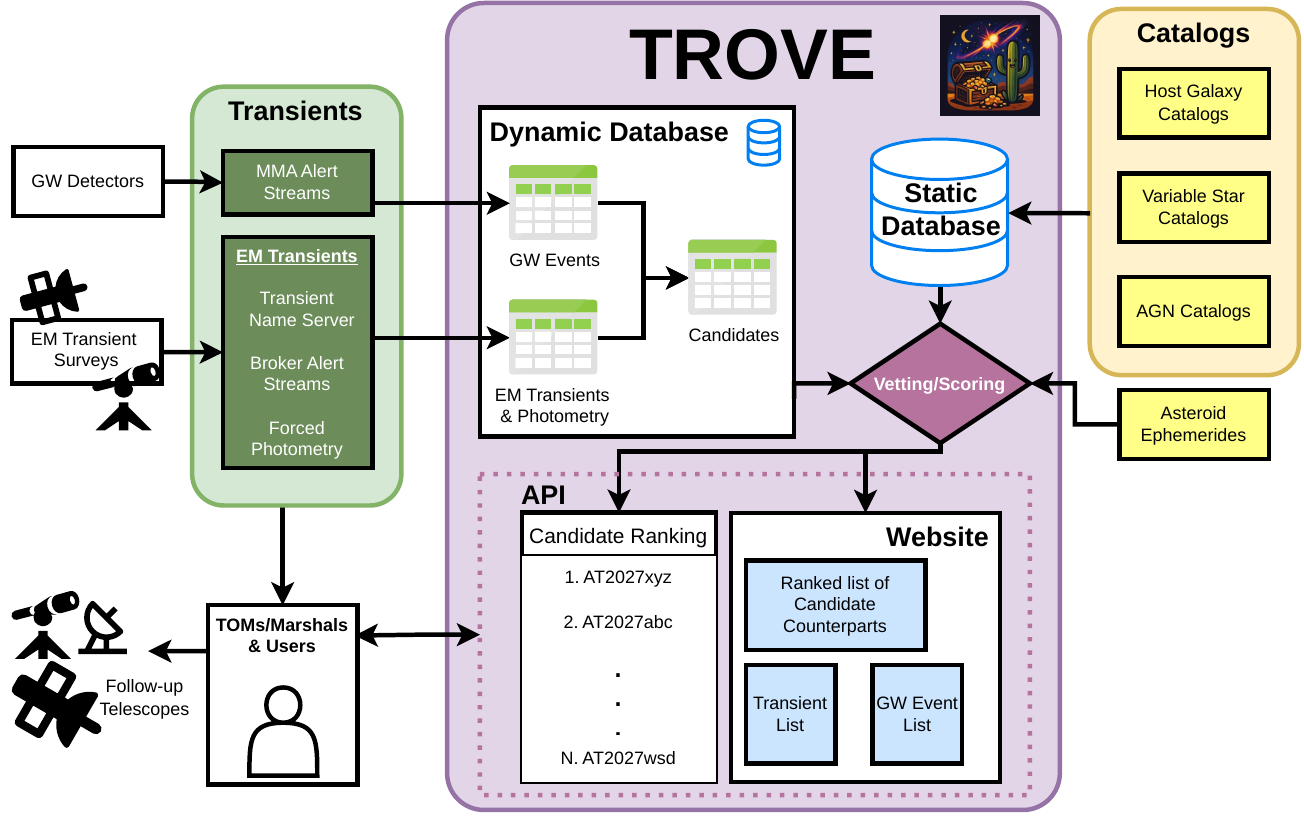}
    \caption{\textbf{Diagram of the TROVE infrastructure and how we envision users interacting with TROVE.} A typical existing workflow is shown in the left column, where the community follows-up newly reported transients after following custom vetting workflows. TROVE seamlessly integrates into this existing workflow, empowering users to follow standard vetting procedures. TROVE includes two databases populated with information from TNS, brokers, forced photometry servers (ATLAS and ZTF), MMA alert streams, and public static catalogs of galaxies, variable stars, asteroids, and AGN. This information is accessible to users via a website and API, allowing for direct integration into existing TOMs/Marshalls, and enabling rapid vetting and improved allocation of follow-up resources.}
    \label{fig:infrastructure-overview}
\end{figure*}
 
By consolidating candidate counterparts and associated photometry, TROVE computes a score for each candidate, such that a high score indicates that existing data, however well-sampled or sparse, are consistent with the expected EM counterpart. By curating a score-ranked list of candidate counterparts, TROVE enables the community to prioritize follow-up of the top candidate counterparts. We note that the absolute value of the score is much less meaningful than the rank of a candidate and, therefore, scores should not be compared across different GW events.
To summarize, TROVE performs the following vetting procedures on each new transient to compute a score within $\sim 0.5$\,s of receiving new information about a candidate, providing a continuously updated ranked list of candidate counterparts (\autoref{fig:infrastructure-overview}):
\begin{itemize}
    \item Crossmatch with $\sim10$ billion galaxy records to identify viable host galaxies and estimate the distance to the transient.
    \item Compare the 3D position of the transient to the reported GW localization volume.
    \item Crossmatch with stellar catalogs to identify and rule out known, and potentially variable, stars.
    \item Crossmatch with the Minor Planet Center (MPC) catalog of solar system objects (SSOs) to rule out asteroids and other small bodies.
    \item Crossmatch with AGN catalogs to identify transients consistent with AGN flares. 
    \item Compare the public light curve to the expected evolution for each class of counterpart.
\end{itemize}
The score of a candidate counterpart based on this analysis is dependent on the type of EM transient expected. For example, an association with an AGN discounts a KN interpretation but is required for a BBH merger induced AGN flare. The results of the TROVE vetting are publicly available via both a web-application user interface (UI) and API.\footnote{\href{https://trove.as.arizona.edu/}{https://trove.as.arizona.edu/}} 

The TROVE dynamic database (\autoref{sec:dynamic-database}) and web-interface (\autoref{sec:webapp}) are built on the TOM Toolkit \citep{2018SPIE10707E..11S,lindstrom_tom_2022}, a Django-based software package for creating TOMs, and have origins in the existing open-source SAGUARO TOM \citep{Lundquist+19, Paterson+21, hosseinzadeh_saguaro_2024}. For TROVE, we omit the observational functionality built into the TOM Toolkit and instead use it for managing candidates and poorly localized events (PLE; e.g., GW events). For vetting purposes, we also extend the TOM Toolkit infrastructure by including a static database of galaxy, AGN, and variable star catalogs (\autoref{sec:static-database}). Finally, we also provide an API for programmatic access to the ranked lists of candidates that we curate (\autoref{sec:api}). \autoref{fig:infrastructure-overview} provides an overview of this infrastructure, and we provide details below. Throughout this section, we are careful to distinguish between the ``dynamic'' database and ``static'' catalogs database. 

\subsection{Dynamic Database}\label{sec:dynamic-database}
The dynamic TROVE database, built on the {\tt PostgreSQL} database management system, is continuously updated with new transients, PLEs, and photometry from public services. We provide an overview of the services used below.

\subsubsection{Alert Streams} \label{sec:alerts}

\noindent\textit{GW Events} ---
For alerts of new GW events, we listen to the IGWN Kafka stream administered via Hermes \citep{mccully_hermes_2024}\footnote{\url{https://hermes.lco.global}} using the \texttt{tom\_alertstreams} package. Each GW alert is automatically parsed using the {\tt tom\_nonlocalizedevents} package. For each GW event, we store all releases of the three-dimensional localization map, all parameter inference information (e.g., event type, instruments used, etc.), and the false alarm rate (FAR).

\noindent\textit{EM Candidate Counterparts} ---
To ingest new EM candidates discovered by all-sky surveys, we query TNS and listen to public alert streams. Unfortunately, a non-negligible fraction ($\sim2.5\%$ in O3; \citealt{rastinejad_systematic_2022}) of candidate counterparts are only reported via GCN circulars. Since GCN circulars are not machine-readable, it is difficult to automatically and robustly ingest these candidates. Instead, we will upload these to TROVE manually. We encourage telescope surveys to report candidate counterparts in as many {\it machine-readable} formats as possible (e.g., Hermes, GCN Notices, and TNS) in addition to their informative GCN circulars.

TNS releases both daily CSV files of the metadata on all existing transients and hourly differential CSVs for transients reported in the past hour. Using these hourly CSVs, we update our target table each hour with new metadata and automatically retrieve photometry for any new or updated targets via a query to the TNS. 

For LSST and Zwicky Transient Facility (ZTF) alerts, we also listen to the ANTARES broker for alerts and photometry \citep{matheson_antares_2021}. ANTARES automatically associates incoming alerts with GW events that occurred in the past 10 days. We contributed a public filter to ANTARES that produces an alert stream that TROVE listens to for new transients within the 95\% region of the most recent localization map. We ingest these alerts, including related metadata and photometry, using the TOM Toolkit {\tt tom\_antares} package. Finally, we also ingest high-energy candidate counterparts from Einstein Probe (EP) via Hermes and the {\tt tom\_alertstreams} package. In the future, we also hope to include other public alert streams (e.g., the La Silla Schmidt Southern Survey, \citealt{miller_silla_2025}; Roman, \citealt{gandhi_identifying_2026}; Argus, \citealt{law_low-cost_2022}; and the Deep Synoptic Array, \citealt{hallinan_dsa-2000_2019}).

\subsubsection{Target and Poorly Localized Event Tables}
We store two types of events in the TROVE dynamic database: (1) well-localized targets (location is known to $\lesssim2''$) and (2) PLEs. The primary distinction between these two types of events is that targets are assigned a coordinate without uncertainty, whereas PLEs are assigned a localization region. Whenever a new target is ingested into the TROVE database, we automatically associate it with PLEs by (1) crossmatching the target coordinates with the PLE 95\% localization and (2) using a PLE-type-dependent time horizon to crossmatch the first photometric detection of the target with the trigger date of the PLE. For BNS/NSBH, SSM, and BBH GW events, we use a time horizon of association of [0,10], [-1,10], and [0,400] days, respectively. This creates a link between a target and PLE that we refer to as a candidate.

For each target, we also store metadata from the TNS and transient alert streams (\autoref{sec:alerts}), as well as photometry from alert streams and forced photometry servers (\autoref{sec:fp}). The metadata includes the transient coordinates, alternative names, redshift (if known), classification (if known), and Milky Way extinction \citep{schlegel_maps_1998,schlafly_measuring_2011}. For each target, we also store all viable host galaxies, AGN associations, variable star associations, and asteroid associations derived from our automated vetting of each target (\autoref{sec:methods}).    

\subsubsection{Forced Photometry} \label{sec:fp}
Both the Asteroid Terrestrial-impact Last Alert System (ATLAS; \citealt{tonry_atlas_2018}) and ZTF surveys provide public forced photometry (FP) servers. For each new transient that we ingest that is bright enough for ATLAS to detect ($o\sim r\lesssim 19.7$\,mag\footnote{\url{https://fallingstar.com/specifications.php}}), we automatically query ATLAS FP \citep{tonry_atlas_2018, smith_design_2020, shingles_release_2021} for the 200 days prior to the GW trigger time to obtain a substantial historical light curve. This allows us to automatically search for pre-transient variability in the light curve. For each ATLAS FP light curve, we follow the processing implemented in SAGUARO \citep{hosseinzadeh_saguaro_2024}, including sigma clipping (at $2.2\sigma$) and stacking to a nightly cadence \citep{david_young_2024_10978969}. Even still, the ATLAS FP process can result in spurious low-significance detections. 

In some cases, ZTF FP is also useful, as it reaches fainter magnitudes than ATLAS. However, the ZTF FP service can take $\sim$days--weeks to run on a single target, making real-time use difficult, if not impossible. Therefore, rather than querying the ZTF FP server for every target, we allow users to request ZTF FP for targets of special interest via the ``Update Lightcurve'' button on each target page (\autoref{fig:candidate-page}). We employ a similar process to YSE-PZ \citep{coulter_d_a_2022_7278430,coulter_yse-pz_2023}: Running ZTF FP on TROVE submits a job to the ZTF FP server under the TROVE account, and TROVE later receives and automatically ingests the contents of an email so it is available to the user. For all ZTF FP light curves, we follow the standard post-processing procedures recommended in \citet{masci_zwicky_2019}.

\subsection{Static Catalog Database}\label{sec:static-database}
Unlike the dynamically updated target, photometry, and GW event database tables, some tables are rarely updated. We have separated these static tables into a catalogs database which is manually updated when a new version of a catalog is released. We summarize the catalogs that we use below, separated into three categories: host-galaxy distance catalogs (\autoref{sec:galaxy-catalogs}), point-source and variable-star catalogs (\autoref{sec:ps-catalogs}), and AGN catalogs (\autoref{sec:agn-catalogs}). All static catalogs are Quad Tree Cube (Q3C) indexed, enabling rapid coordinate-based crossmatching \citep{koposov_q3c_2006}. A summary of the static catalogs is in \autoref{tab:static-catalog-summary}. The suite of catalogs used will evolve with time as new catalogs are released. Users may consult the documentation for an up-to-date version of \autoref{tab:static-catalog-summary}. 

\begin{table*}
    \centering
    \caption{Summary of Static Catalogs Used in TROVE}
    \label{tab:static-catalog-summary}
    \begin{tabular}{llccccl}
    \hline
        {\bf Catalog} & {\bf Version} & & {\bf Vetting Step} & & {\bf ${P_{cc}}$ Mag Filter} & {\bf Reference(s)} \\
         & & Galaxy? & (Variable) Star? & AGN? & & \\\hline
        ALLWISE & --- & \xmark & \xmark & \cmark & --- & (1) \\
        ASAS-SN VS & X & \xmark & \cmark & \xmark & --- & (2)\\
        Cosmicflows & 4 & \cmark & \xmark & \xmark & $r$ & (3) \\
        DELVE & DR3 & \cmark & \xmark & \xmark & $r$ & (4)\\
        DESI & DR1 & \cmark & \cmark & \cmark & $r$ & (5) \\
        Dorado Cluster Catalog & --- & \cmark & \xmark & \xmark & $r$ & (6) \\
        EVCC & --- & \cmark & \xmark & \xmark & $r$ & (7)\\
        Fornax Cluster Catalog & --- & \cmark & \xmark & \xmark & $r$ & (8) \\
        Gaia VS & DR3 & \xmark & \cmark & \xmark & --- & (9) \\
        GLADE+ & --- & \cmark & \xmark & \xmark & $B$ & (10) \\
        GWGC & --- & \cmark & \xmark & \xmark & $B$ & (11) \\
        HECATE & 2 & \cmark & \xmark & \xmark & $r$ & (12) \\
        LS & DR9 (North) & \cmark & \xmark & \xmark & $r$ & (13) \\
        LS & DR10 (South) & \cmark & \xmark & \xmark & $r$ & (14) \\
        Milliquas & 8 & \cmark & \xmark & \cmark & ---& (15) \\
        NED-LVS & --- & \cmark & \xmark & \xmark & $J$ & (16) \\
        PS1 STRM & --- & \cmark & \cmark & \cmark & $r$ & (17) \\
        Roma-BZCAT & --- & \cmark & \xmark & \cmark & --- & (18) \\
        SDSS & DR12 & \cmark & \xmark & \xmark & $r$ & (19)  \\
        ZTF VS & --- & \xmark & \cmark & \xmark & --- & (20) \\
        \hline
    \end{tabular}
    \tablenotetext{}{\footnotesize A \cmark\ indicates that we crossmatch against this catalog. An \xmark\ indicates that we do not crossmatch against this catalog. }
    \tablenotetext{}{\footnotesize
    (1) \citet{2010AJ....140.1868W,2013wise.rept....1C};
    (2) \citet{shappee_man_2014, 2023MNRAS.519.5271C}; 
    (3) \citet{2023ApJ...944...94T}; 
    (4) \citet{2022ApJS..261...38D}; 
    (5) \citet{2026AJ....171..285D}; 
    (6) \citet{2020A&A...643A.176R, 2021JApA...42...31R, 2022A&A...664A.192R, 2024A&A...690A..69M};
    (7) \citet{2014ApJS..215...22K}; 
    (8) \citet{2024MNRAS.530.3787S};
    (9) \citet{rimoldini_gaia_2023}; 
    (10) \citet{2022MNRAS.514.1403D}; 
    (11) \citet{2011CQGra..28h5016W}; 
    (12) \citet{2026MNRAS.548ag522K}; 
    (13) \citet{2019AJ....157..168D,2022RAA....22f5001Z}; 
    (14) \citet{2019AJ....157..168D,li_photometric_2024}; 
    (15) \citet{2023OJAp....6E..49F}; 
    (16) \citet{2023ApJS..268...14C}; 
    (17) \citet{2018PASP..130l8001T,2021MNRAS.500.1633B}; 
    (18) \citet{2015Ap&SS.357...75M}; 
    (19) \citet{2015ApJS..219...12A}; 
    (20) \citet{2020ApJS..249...18C}
    }
\end{table*}

\subsubsection{Host Galaxy Catalogs}\label{sec:galaxy-catalogs}
To create a ranked list of viable host galaxies for each candidate, we include a comprehensive list of galaxy catalogs in TROVE (\autoref{tab:static-catalog-summary}). Several are dedicated galaxy catalogs that include only sources known to be galaxies, along with metadata such as redshift and/or distance. We also consider dedicated AGN catalogs as possible host galaxies. However, we also crossmatch against catalogs from other surveys that include both galaxies and stars. Therefore, we apply the following cuts to those catalogs to ensure we exclude stellar sources.

For DELVE DR3, we consider anything with $g$-band magnitude between 22 and 19 ($22 \geqslant {\tt mag\_auto\_g } \geqslant 19$; following \citealt{2022ApJS..261...38D}) and sufficiently extended (${\tt ext\_coadd} \geqslant 2$) to be a galaxy. 
For DESI DR1, we only consider anything with positive $r$-band flux (${\tt flux\_r} > 0$), reliable (${\tt zwarn } = 0$) and positive redshift (${\tt z} > 0$), and spectrally classified as a galaxy or AGN ({\tt spectype=\textquotesingle GALAXY\textquotesingle} or {\tt spectype=\textquotesingle QSO\textquotesingle} ). We use the primary redshift for the target (${\tt zcat\_primary} = {\tt True}$). 
For PS1, to search for non-AGN galaxies we require that the source is unlikely a point source (${\tt ps\_score} < 0.83$; as in \citealt{2018PASP..130l8001T}), has a high galaxy probability (${\tt prob\_galaxy} > 0.7$), has a low stellar probability (${\tt prob\_star} < 0.7$), and has a mean PSF magnitude greater than 0 (${\tt rmeanpsfmag > 0}$; to remove galaxies with missing $r$ magnitudes). To also include PS1 AGN as possible host galaxies we also include rows that are likely AGN (${\tt prob\_qso} > 0.7$) but unlikely galaxies or stars (${\tt prob\_galaxy} < 0.7$ and ${\tt prob\_star} < 0.7$). 
For SDSS DR12, we only include objects that have reliable redshifts (using the zwarning flag ${\tt f\_zsp = 0}$). We then consider objects that are classified as a galaxy (${\tt classifier=3}$ {\it and} {\tt spclass=\textquotesingle GALAXY\textquotesingle}) or objects that are classified as AGN ({\tt spclass=\textquotesingle QSO\textquotesingle}).
Finally, for both LS DR9 and DR10, we require positive $r$-band flux (${ \tt flux\_r} > 0$) and non-stellar morphology ({\tt type} or {\tt mtype != \tt \textquotesingle PSF\textquotesingle}). 
In its entirety, our catalogs sum to $\sim10$ billion galaxy records that we crossmatch against, all of which include distance information.

For host association and distance comparison, we must post-process some catalogs to ensure we have the necessary information (\autoref{sec:methods}). If a galaxy catalog provides a distance, we use that distance. Otherwise, we convert the redshift and redshift uncertainties to a luminosity distance. For host association, we need a galaxy magnitude to compute the probability of chance coincidence ($P_{\mathrm{cc}}$). We provide the filter used for this calculation in \autoref{tab:static-catalog-summary}. For DESI DR1 and SDSS DR12 we convert the flux from nanomaggies to magnitude using the standard equation $m = 22.5-2.5n$, where $n$ is the flux in nanomaggies and $m$ is the apparent magnitude. We assume nominal distances to Virgo (for EVCC), Dorado, and Fornax of $18^{+4}_{-2}$\,Mpc \citep{ACSVCS, EVCC, NGVS}, $17.69\pm2$\,Mpc \citep[][where we adopt a nominal $2$\,Mpc uncertainty]{2020A&A...643A.176R}, and $20.0\pm1.5$\,Mpc \citep{2009ApJ...694..556B}, respectively.

By aggregating many galaxy catalogs, we can produce an estimated distance to a candidate in real time through automated vetting procedures, rather than relying solely on follow-up observations. We describe how we automatically crossmatch with these galaxy catalogs and, eventually, choose a distance for vetting in \autoref{sec:host-galaxy-assoc-and-dist}.

\subsubsection{Variable Star and Point Source Catalogs}\label{sec:ps-catalogs}
To check for interloping variable stars in alert streams and TNS-reported transients, we ingest numerous stellar catalogs and search for known variable stars within $2\arcsec$ of a candidate.
For curated variable star catalogs, we use the ASAS-SN Variable Star Catalog X \citep{shappee_man_2014, 2023MNRAS.519.5271C}, ZTF Variable Star Catalog \citep{2020ApJS..249...18C}, and the Gaia Variable Star Catalog DR3 \citep{rimoldini_gaia_2023}. To supplement the other variable star catalogs, we also use the point-source classifications from PS1. For PS1, we treat anything with ${\tt ps\_score}>0.83$ and ${\tt prob\_galaxy}<0.7$ as a star, following \citet{2018PASP..130l8001T} and \citet{2021MNRAS.500.1633B}. For DESI DR1, we treat anything with a stellar spectral type as a star ({\tt spectype=\textquotesingle star\textquotesingle}). 

\subsubsection{AGN Catalogs}\label{sec:agn-catalogs}
We include a comprehensive set of AGN catalogs in TROVE to search for AGN within $2\arcsec$ of a candidate. We discuss how this impacts the score in \autoref{sec:vs-agn-vetting-method}. We include the AGN catalogs Roma-BZCAT \citep{2015Ap&SS.357...75M} and Milliquas v8 \citep{2023OJAp....6E..49F}. To supplement these dedicated AGN catalogs, we also include objects classified as AGN in other catalogs. For DESI DR1 \citep{2026AJ....171..285D}, we consider anything with spectral type ``QSO'' an AGN ({\tt spectype=\textquotesingle QSO\textquotesingle}). For PS1 \citep{2018PASP..130l8001T,2021MNRAS.500.1633B}, we use the quasar probability column and consider anything with ${\tt prob\_qso} > 0.7$ an AGN.

Finally, if no cataloged AGN lies within $2\arcsec$ of the candidate position, we further supplement cataloged AGN by searching ALLWISE \citep{2010AJ....140.1868W, 2013wise.rept....1C} for infrared-selected AGN. Following \citet{assef_wise_2018}, we first require $W1 > 8$\,mag, $W2 > 7$\,mag, a $W2$ SNR above 5, no external flags, and no contamination flags in $W1$ and $W2$. After performing these cuts, to identify AGN we use equation (4) from \citet{assef_wise_2018} with $(\alpha_R,\,\beta_R,\,\gamma_R)=(0.650,\,0.153,\,13.86)$, which are based on their 90\% reliability criterion.

\subsection{Web Application}\label{sec:webapp}
\begin{figure}
    \centering
    \includegraphics[width=0.74\linewidth]{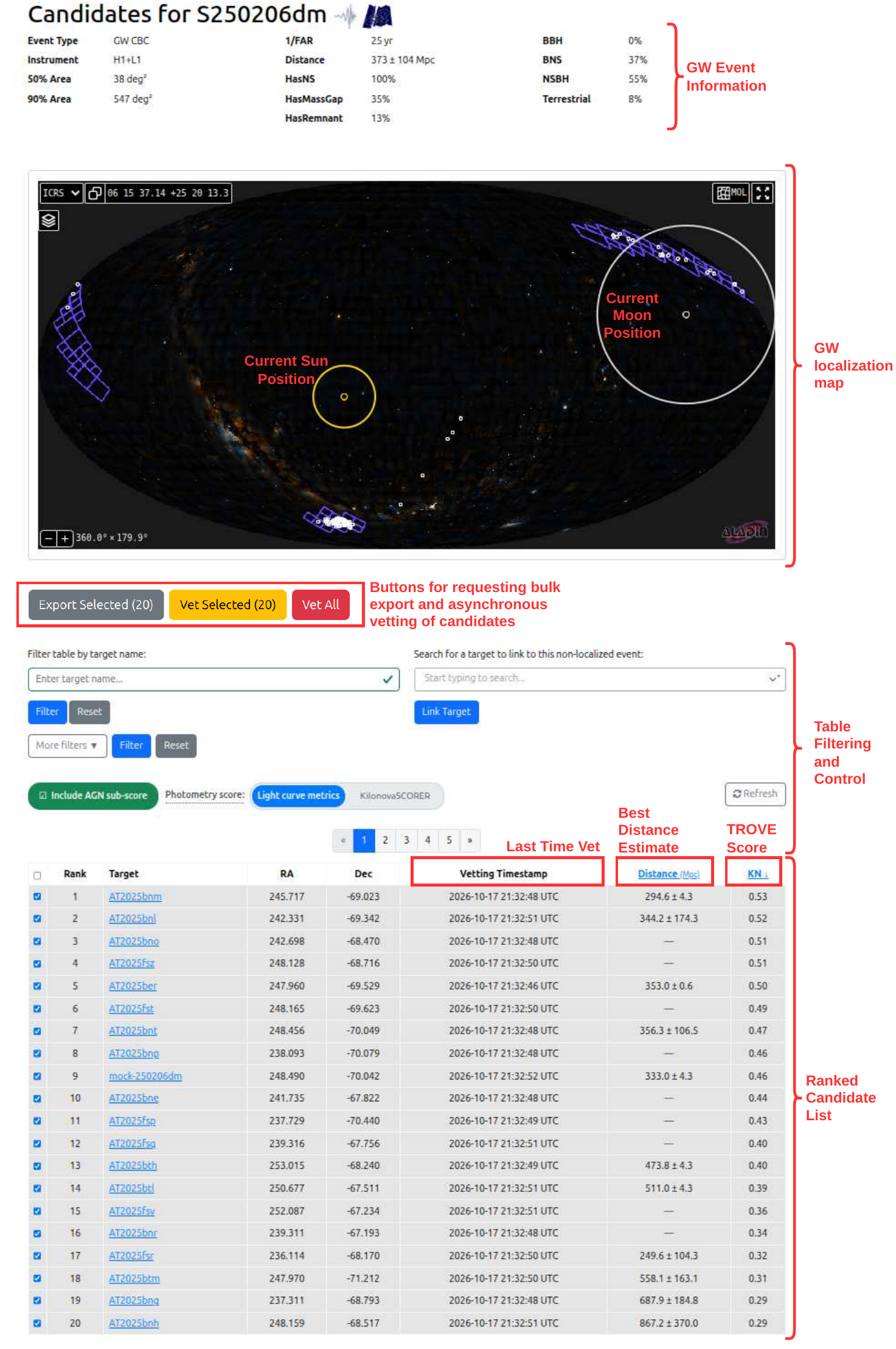}
    \caption{\textbf{The TROVE website page for an individual GW event, S\,250206dm, a candidate BNS/NSBH merger.} This page highlights the GW metadata, localization, and a ranked list of candidate counterparts. Clickable buttons allow the user to export a CSV or vet selected candidates or vet all candidates. The candidate list can be filtered by candidate name, distance, coordinates, and time of first detection. Toggle buttons allow the user to include or exclude the AGN subscore, and adjust the photometric scoring method.}
    \label{fig:eventcandidate-page}
\end{figure}

\begin{figure}
    \centering
    \includegraphics[width=0.9\linewidth]{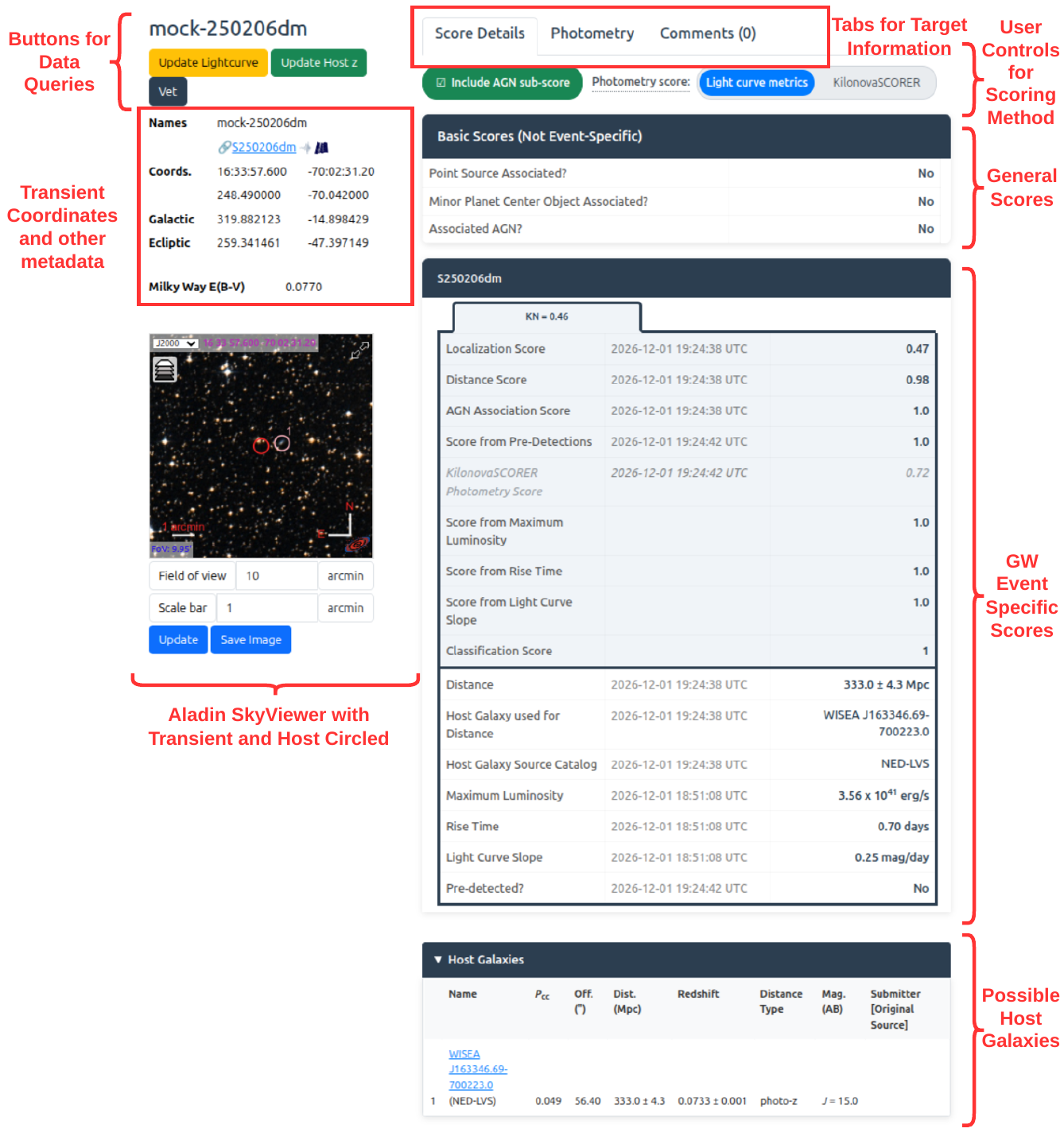}
    \caption{\textbf{The TROVE website page for an individual candidate counterpart, ``mock-250206dm''}. mock-250206dm is a simulated KN which is the subject of the injection test in \autoref{sec:250206dm-injection}. In the left column we show metadata on the transient, an Aladin Lite Sky Viewer showing the transient location compared to the assigned host galaxy, and provide an option for the user to update the light curve (search for public photometry and query forced photometry servers), host redshift, and re-vet a candidate. In the right column we show details for the total calculated KN score. As in Figure~\ref{fig:eventcandidate-page}, toggleable buttons allow the user to include or exclude the AGN subscore in the overall score and choose how the photometry subscore of the candidate is computed. We also include tabs for viewing the candidate's photometry and viewing or leaving public comments on the candidate. This comments tab may be used to share follow-up plans with the community.}
    \label{fig:candidate-page}
\end{figure}

We briefly describe the features available in the web application\footnote{For full details, see the TROVE documentation at \href{https://trove.as.arizona.edu/docs/}{https://trove.as.arizona.edu/docs/}.}. The web application includes five primary aspects: (1) a home page, (2) a list of PLEs, (3) a list of candidate EM counterparts, (4) a page for each individual PLE (\autoref{fig:eventcandidate-page}), and (5) a page for each individual target (\autoref{fig:candidate-page}). The navigation bar includes a general search box that lets users search for both PLEs and targets by name.

{\it Home Page} --- The TROVE home page is the launchpad for the entire application. For new users, when they arrive at this home page, they are encouraged to register for an account. All new registrations must be manually approved by the core development team, usually within $\sim$$1-2$~days of request. Without an account a user is unable to access the large majority of features available on TROVE\footnote{While we would love to make this a completely open application, bots have the annoying habit of spamming any button you give them access to!}. On the home page we maintain a table of the latest GW events reported by IGWN with $\geq1$ EM candidate, as well as a PLE spotlight. We also maintain a countdown to the next major event in multimessenger astronomy (e.g., days until the start of IGWN Intermediate Run 1; IR1). Finally, we highlight the latest user comments on EM candidates. 

{\it Poorly Localized Event Page} --- From the home page, a user can navigate to an individual PLE page from the links available in the latest GW event table and/or by searching. These individual PLE pages (\autoref{fig:eventcandidate-page}) include basic properties of a PLE, a skymap showing the localization region and locations of all candidate counterparts, and a ranked list of all candidate counterparts. In the case that a new candidate is reported only in a GCN, a user is able to create a candidate and link new targets to the PLE as a candidate counterpart. Users are also able to click buttons that perform bulk actions on the table, including buttons to re-vet selected (up to 20 at a time) or all candidates, or export a CSV file of selected candidates' information.  Finally, a user has some options for the methods used for ranking the counterparts, including the ability to disable AGN filtering and choose the photometry scoring method they use.

{\it Candidate Page} --- A user may search for a candidate of interest, or navigate to the individual candidate page from the individual PLE page (e.g., Figure~\ref{fig:eventcandidate-page}). The individual candidate page (e.g., Figure~\ref{fig:candidate-page}) includes all metadata on the target. It also includes buttons that allow the user to re-vet an individual candidate and request both ATLAS and ZTF forced photometry on a candidate of interest. We then also provide all of the individual details used for vetting, including (1) all subscores (\autoref{sec:methods}), (2) light curve metrics and corresponding score factors (existence of pre-detections, maximum luminosity, rise time, and decay rate, as available), (3) associated AGN, (4) associated asteroids, (5) associated variable stars, and (6) all potential host galaxies. We also display all host galaxies on an embedded Aladin Lite Sky Viewer \citep{boch_aladin_2017, baumann_aladin_2022} with the target labeled, allowing the user to visually inspect the host galaxy association. On a separate tab, we display the light curve with all photometry and our best-fit powerlaw or broken powerlaw that we used to derive light curve metrics. Finally, we provide a third tab where users can view or leave public comments about the source.

{\it Other Useful Pages} --- Finally, users are also able to view full lists of all PLEs and EM candidates that TROVE stores. The PLE list page allows users to filter all PLEs by type and metadata (e.g., average distance to a GW event). From the EM candidate list page, a user is able to filter candidates by association to an event and properties (e.g., perform a cone search or search by redshift range). From this page, users may also create new candidates and associate them with existing PLEs stored in TROVE.

\subsubsection{User-Submitted Host Galaxy Redshifts}
During a follow-up campaign, the community will often obtain spectroscopic redshifts for the putative host galaxy of some candidate of interest. As of yet, these redshifts are usually only reported via GCNs; no central repository of these galaxy redshifts exists. In TROVE, users may provide a measurement of some galaxy's redshift via the ``Update Host $z$'' button on a candidate's page (\autoref{fig:candidate-page}). Users select the galaxy from their preferred catalog and provide the redshift. This creates a duplicate of this galaxy in our database, with the new redshift, which will supersede other distances when computing a distance score (\autoref{sec:host-galaxy-assoc-and-dist}). By allowing the community to communicate these redshifts, we seek to minimize redundant use of precious spectroscopic resources.

\subsubsection{Commenting on Candidates}

Users may submit comments on candidates of interest. These comments can make follow-up efforts more efficient and avoid redundant observations if, e.g., teams report that they plan to obtain deep photometry or a spectrum of a candidate. Comments appear on the page for a given candidate (\autoref{fig:candidate-page}), and the latest comments appear on the homepage of the web application.

\subsection{API}\label{sec:api}
One of the most powerful aspects of the TROVE infrastructure is the available API endpoints that allow for automated integration of TROVE candidate rankings into any existing infrastructure (e.g., existing TOMs/Marshalls). The TROVE API is built using {\tt django-ninja} and follows the RESTful API standards. The API endpoints are available via standard shell commands (e.g., {\tt curl}) and Python packages (e.g., {\tt requests}). As part of the TROVE documentation, we include detailed examples for use of the API\footnote{\href{https://trove.as.arizona.edu/api/docs}{https://trove.as.arizona.edu/api/docs}}. 

We currently support three API endpoints. First, we allow users to obtain a ranked list of all candidates, and associated scores, for a PLE based on the GraceDB ID (e.g., ``GW170817'' or ``S250206dm''). This first endpoint also includes an optional parameter that allows the user to filter by candidate names (e.g., the TNS name of the candidate) to only return the score for one, or a few, specific PLE and candidate(s). Second, and built off the former, a user is able to get a ranked list of candidates associated with a PLE from the GraceDB ID and a cone search. This may be used to build a ranked list of candidate counterparts visible to a specific telescope. Finally, the third endpoint is for uploading new candidates and new photometry associated with those candidates. After uploading a new candidate it will be automatically associated with any PLEs and scored, allowing the user to send a get request for that candidate's score within $\lesssim 1$ minute of upload.

\subsection{Automated Portions of the Infrastructure}

We highlight the portions of the TROVE infrastructure that are automated, and those that are not. The large majority of TROVE is a fully automatic process, including:
\begin{enumerate}
    \item Ingestion of PLEs, including their localization and metadata.
    \item Ingestion of transients that lie within the localizations of PLEs, including from TNS, LSST, and ZTF.
    \item Updates to transient metadata (e.g., coordinates, classification, redshift) based on updated information on TNS.
    \item Association of new transients with PLEs to create candidates.
    \item Real-time vetting of new candidates.
    \item Ingestion of new photometry from LSST and ZTF.
    \item Running ATLAS FP on each new candidate, as long as ATLAS FP will be constraining for the light curve evolution. For example, we do not run ATLAS FP on faint transients discovered in LSST and instead rely on archival photometry from the brokers.
\end{enumerate}
The only portions of the infrastructure that are currently not automated are:
\begin{enumerate}
    \item Running ZTF FP. As requested by ZTF, we only perform ZTF FP on candidates of particular interest upon user request via the ``Update Lightcurve'' button.
    \item Updates to the TNS light curves. Unfortunately, the current TNS API prevents us from automating this. However, when a user clicks the ``Update Lightcurve'' button or ``Vet'' button, TROVE queries TNS for any updated photometry.
    \item Re-vetting all transients associated with a PLE. This is quite computationally expensive to do automatically and we instead provide a ``Vet All'' button for users to click when needed. This button is placed inactive for two hours after it is used by any user, given how computationally expensive it is.
    \item Ingestion of photometry from all-sky surveys that do not administer a Kafka stream or report transients to the TNS in real time. Currently, this will need to happen through an API call from the surveys that upload relevant candidates and photometry. We strongly encourage other all-sky surveys to report photometry in a machine readable format (e.g., a Kafka stream or TNS).
    \item Ingestion of galaxies' spectroscopic redshifts obtained during a follow-up campaign. It is infeasible to {\it automatically} collect this data from GCNs and no central repositories exist; we aim to fill this niche by allowing users to submit host redshifts. We will attempt to upload host galaxy redshifts reported in GCNs. In addition to reporting these host redshifts via a GCN, we strongly encourage users to upload them to TROVE. 
\end{enumerate}

\subsection{Continuous Development, Integration, and Deployment}

This paper describes the first version of TROVE. However, TROVE is open source and continuously being developed, and we set up the TROVE infrastructure to ensure minimal downtime. Development of TROVE depends on multiple instances of the database and server: an integration instance for testing out new features; staging for rehearsing the deployment of these features; and production, the version used by the community. We use continuous integration/continuous deployment principles to test the code before merging changes into any of these three instances. All three deployments exist as containers managed via Docker Compose, making it easy to deploy to other systems. 

Those interested in contributing to development should consult the documentation\footnote{\url{https://trove.as.arizona.edu/docs/dev.html}}. During development, in late Summer/Fall 2026, we benefited from extensive beta testing\footnote{If interested in said guide for the sake of your own beta testing, reach out to the authors}. We are grateful to all those who contributed feedback during the beta testing stage.

\section{Scoring Methods \& Algorithms} \label{sec:methods}

\newcommand{\desc}[1]{\parbox[t]{5cm}{\raggedright #1\strut}}

\begin{table}
    \centering
    \caption{Summary of TROVE Subscores}
    \label{tab:subscore-summary}
    \begin{tabular}{lllll}
    \hline
         Subscore (Symbol)\tablenotemark{\dag} & Section & Description & Conditions\tablenotemark{\ddag} & GW Merger Type \\
         \hline
         Localization ($S_{\rm 2D}$) & \autoref{sec:localization-score} & \desc{Candidate location within GW localization map.} & --- & All \\
         Distance ($S_{\rm dist}$) & \autoref{sec:host-galaxy-assoc-and-dist} & \desc{Comparison of the GW distance to the candidate/host distance.} & \autoref{eq:distscore} & All \\
         AGN ($S_{\rm AGN,T}$) & \autoref{sec:vs-agn-vetting-method} & \desc{Association with an AGN. Differs for BBH events as compared to BNS, NSBH, SSM events.} & $r<2\arcsec$ & All \\
         Point Source ($S_{\rm PS}$) & \autoref{sec:vs-agn-vetting-method} & \desc{Association to variable stars and other point sources. Candidates to BBH events are only compared to variable stars.} & $r<2\arcsec$ & All \\
         SSO ($S_{\rm SSO}$) & \autoref{sec:sso-association} & \desc{Association with known SSOs to eliminate asteroids.} & $>$$1$ detection and $r<25\arcsec$ & All \\
         Nuclear Offset ($S_{\rm NO,T}$) & \autoref{sec:nuc-offset-score} & \desc{Describes the proximity to nucleus of host galaxy/AGN.} & \autoref{eq:score-nuclear-ofset} & BBH \\
         Classification ($S_{\rm cls,T}$) & \autoref{sec:class-score} & \desc{Eliminates candidates classified as incompatible transient types.} & --- & All \\
         Photometry ($S_{\rm phot,T}$) & \autoref{sec:phot-score} & \desc{Compares the public light curve to model expectations. Differs for each expected transient type.} & Table \ref{tab:photom-metrics} & All \\
         \hline
    \end{tabular}
    \tablenotetext{\dag}{A T subscript indicates that the subscore is dependent on the expected transient type.}
    \tablenotetext{\ddag}{$r$ is the cross-match radius.}
\end{table}

\begin{figure}
    \centering
    \includegraphics[width=0.95\linewidth]{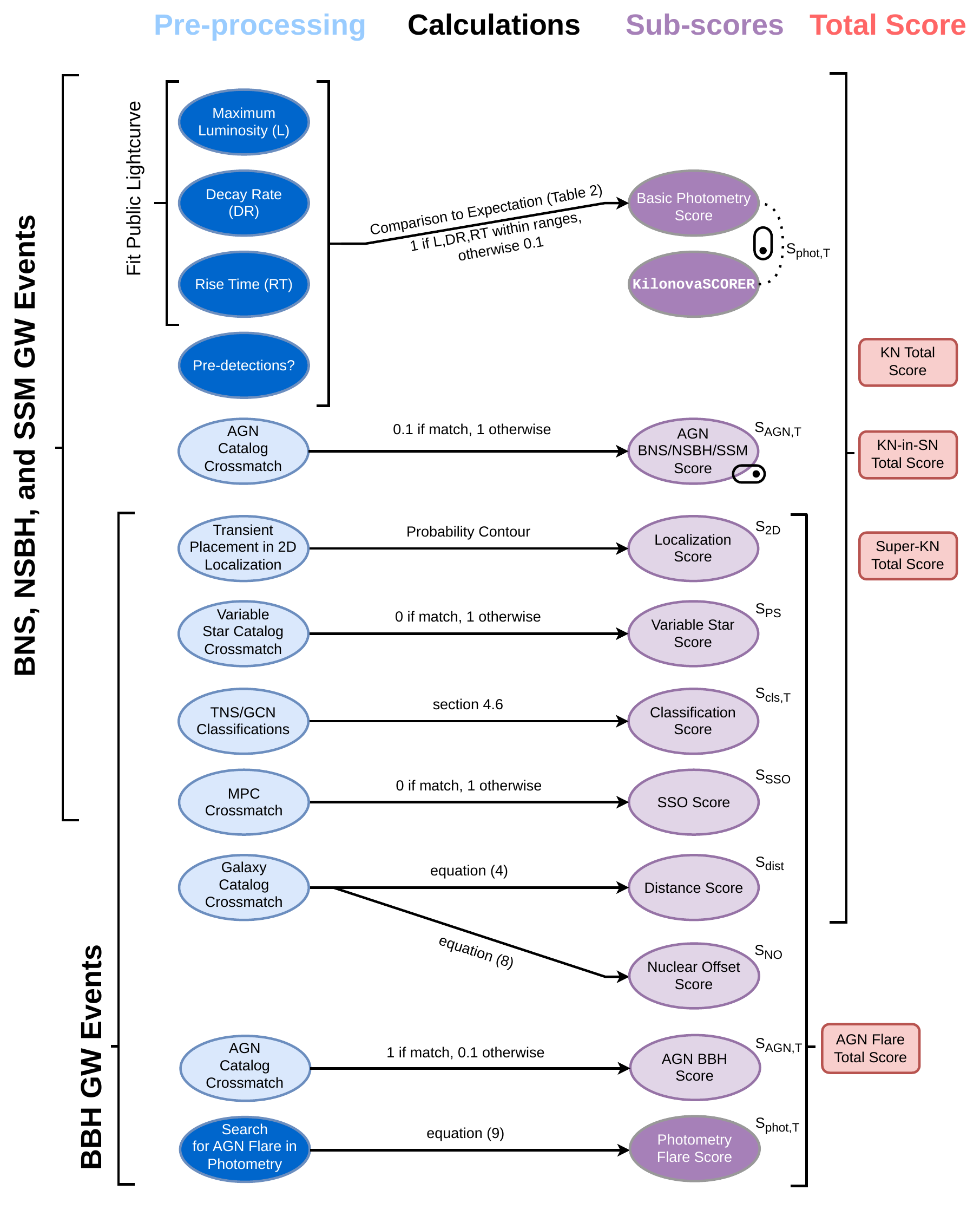}
    \caption{\textbf{Flow chart depicting how different subscores are calculated and combined to compute a total score for ranking candidate counterparts.} The final score depends on the GW type and user settings. The toggles represent locations where users have choices about the score. Darker colors represent photometric score factors derived from the public light curve.}
    \label{fig:scoring-summary}
\end{figure}

Each candidate receives an overall score between 0.0 (disfavored) and 1.0 (favored), which is a factor of various subscores. In general, the final score used to produce a ranked list of candidate counterparts is given by
\begin{equation}\label{eqn:overallscore} 
    S_T = S_{\mathrm{2D}} \times S_{\mathrm{dist}} \times S_{\mathrm{PS}} \times S_{{\rm SSO}} \times S_{{\rm other},T}\;,
\end{equation}
where $S_{{\rm other},T}$ encapsulates the transient-specific subscores. \autoref{fig:scoring-summary} and \autoref{tab:subscore-summary} provide a summary of these subscores and how they contribute to the transient-specific total score, $S_T$. In general, this $S_{{\rm other},T}$ can be the product of other types of subscores including $S_{\mathrm{AGN},T}$, $S_{\mathrm{phot},T}$, $S_{\mathrm{NO},T}$, and $S_{\mathrm{cls},T}$ defined in \autoref{tab:subscore-summary}. In this section, we summarize our methods and algorithms for deriving these subscores. In \autoref{sec:scoring} we describe the derivation of the overall score from these subscores.

\subsection{Localization Score}\label{sec:localization-score}

The localization score quantifies the probability that a candidate is associated with the PLE based on the PLE's 2D localization map. For GW events in particular, the IGWN provides a posterior localization Hierarchical Equal Area isoLatitude Pixelization (HEALPix) map with pixels containing a probability density that quantifies the likelihood that the GW event originated within that pixel, normalized such that integrating over the entire sky gives a probability of 1 \citep{singer_rapid_2016}. To calculate the localization score, we follow \citet{singer_going_2016, singer_supplement_2016}. We first find the HEALPix tile within the GW localization map that contains the candidate coordinates. The localization score $S_{\rm 2D}$ is then computed by integrating over the probability densities that are greater than the contour corresponding to the pixel that contains the transient.

\subsection{Host Galaxy Association \& Distance Scoring}\label{sec:host-galaxy-assoc-and-dist}

We query all host-galaxy catalogs in our database for galaxies within $5\arcmin$ (conservatively large, given expected host-transient offsets and typical distances to GW events) of a candidate coordinate. For each of these galaxies, we compute the probability of chance coincidence \citep{bloom_observed_2002, berger_short_2010}. In TROVE, we choose to use $P_{cc}$ over other, more advanced, host association algorithms (e.g., Probabilistic Association of Transients to their Hosts; PATH; \citealt{aggarwal_probabilistic_2021}) due to its simple analytic form that enables rapid computation with a diverse set of galaxy catalogs. For example, PATH requires angular size estimates and a probability that a galaxy in an image is unseen, quantities which are difficult to compute in a consistent way for our large, heterogeneous set of galaxy catalogs.

We briefly acknowledge that there are known limitations to our implementation of the $P_{cc}$ score. First, $P_{cc}$ is calibrated to $r$-band, but the galaxy catalogs include different filters (e.g., \autoref{tab:static-catalog-summary}). In TROVE we assume the nearest filter to $r$ from each catalog. To understand the impact of this assumption, we compute $P_{cc}$ for several examples of real transients based on $r$-band number counts (what TROVE is using) versus near-infrared number counts (what would be used in an ideal case), using the $J$-band magnitude in each computation \citep{Metcalfe2006}. In all cases, we find that the difference in $P_{cc}$ does not have an effect on the host galaxy association, and there is precedent for this assumption in the literature \citep[e.g.,][]{aggarwal_probabilistic_2021}. Second, the magnitudes provided by some catalogs are aperture magnitudes with a fixed size, while others use a model-dependent or variable aperture informed by the galaxy shape and size (e.g., HECATE provides a Kron magnitude). We therefore must use a diverse set of magnitude types for $P_{cc}$, which may introduce small fluctuations in the exact values computed, but it is not expected to significantly impact the host association.

We consider all galaxies with $P_{cc} < 0.15$ as potential host galaxies. If there are no galaxies with $P_{cc} < 0.15$, we conservatively assume the distance to the candidate is the GW distance for downstream scoring analyses (i.e., for determining the peak luminosity of the transient in \autoref{sec:phot-score}). Hence, when we fail to identify a host galaxy, the distance score is $S_{\rm dist} = 1$. 

\begin{figure*}
    \centering
    \includegraphics[width=\linewidth]{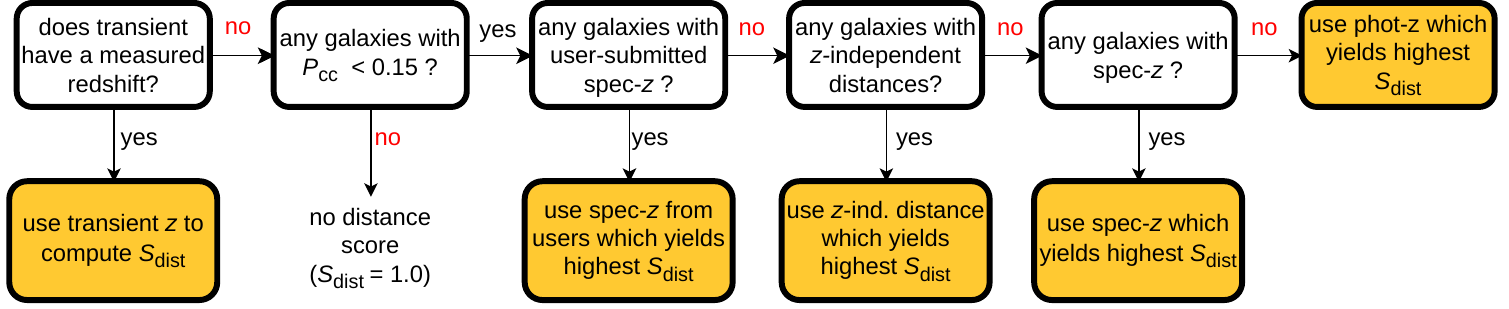}
    \caption{\textbf{Decision tree depicting how we determine the distance used for the distance score.} The tree begins in the upper left corner. White boxes represent decision points and yellow boxes end points.}
    \label{fig:host-dist-score}
\end{figure*}

For all galaxies with $P_{cc} < 0.15$, we use the algorithm outlined in \autoref{fig:host-dist-score} to select a distance type to the transient and/or most likely host. This allows us to prioritize specific types of distances over others. We choose, if known, first the transient redshift (e.g., as reported to the TNS), then any user-submitted galaxy redshifts, then a redshift-independent distance (best for nearby galaxies), then a spectroscopic galaxy redshift, and, finally, if none of the others are known, a photometric galaxy redshift. 

For each potential host galaxy in the distance-type category, we use the cataloged redshift/distance to compute a distance score, $\distscore$. We conservatively assume the maximum $\distscore$ from the list of potential host galaxies in the selected distance-type category when computing the overall score. \franz25~introduced the Bhattacharyya coefficient \citep{bhattacharyya_1943} as a method for quantifying $\distscore$. While probabilistically accurate, this method fails to match intuition when the uncertainty on the candidate distance is $\candsig \ll 1$ (i.e., for spectroscopic redshifts). As an example, consider a candidate in a galaxy at distance $\canddist = \gwdist + 1\gwsig$, where $\gwdist$ is the mean GW distance along the line of sight and $\gwsig$ is the uncertainty on the GW distance. For this galaxy, the Bhattacharyya coefficient (which ranges from 0 to 1) will be $\sim$$0.3$ even though candidates with similar hosts have historically received much attention from the community for follow-up. In contrast, when $\candsig > \gwsig$, the Bhattacharyya coefficient is quite successful at reproducing intuition by computing the joint probability of the two distributions. Since TROVE considers both spectroscopic and photometric redshifts, a score that can handle both regimes is essential. 

Therefore, we improve upon the distance scoring presented in \franz25~by splitting the distance score into both a low ($\candsig \ll 1$) and high ($\candsig \gg 1$) uncertainty regime, adding an additional factor to increase the $\distscore$ in the low uncertainty regime (e.g., spectroscopic redshifts). To accomplish this, we devise a distance score as a weighted combination of a smooth tophat $T_s$ and the Bhattacharyya coefficient $B_c$,
\begin{align}
    \distscore = (1-w)T_s + wB_c\;,\label{eq:distscore}
\end{align}
where the weight $w$ is defined such that $T_s$ is preferred in the $\candsig \ll 1$ regime whereas $B_c$ is preferred in the $\candsig \gg 1$ regime, with a smooth transition between. We provide the derivations and analytic forms of $T_s$, $w$, and $B_c$ in \autoref{app:dist}. 

\subsection{Star \& AGN Association} \label{sec:vs-agn-vetting-method}

For both star and AGN association, we check public catalogs (\autoref{tab:static-catalog-summary}) for a known source within $2\arcsec$ of the candidate. If we find a match in a star or AGN catalog, we label the candidate accordingly. For transient type $T$, if a candidate is associated with a star, the point-source (PS) score is set to 0: $S_T = S_{\rm PS} = 0$ for all transient types.

For AGN scoring, we set a minimum score of $0.1$, as the completeness of our AGN catalogs is poorly known. If a candidate is associated with an AGN and the expected EM candidate is a KN, KN-in-SN, or super-KN, the AGN score is set to 0.1: $S_{AGN,T} = 0.1$. On the other hand, if the PLE is a BBH and the candidate is {\it not} associated with an AGN, the AGN score is set to 0.1: $S_{\rm AGN,AGN-flare} = 0.1$.   

\subsection{Solar System Object Association} \label{sec:sso-association}

To eliminate known SSOs from the list of candidates, we crossmatch with the MPC catalog of SSO ephemerides. Since performing the orbital calculation can be time consuming, we first check if a candidate has more than one $>$$5\sigma$ detection separated by at least 12 hours; if it does then it is very unlikely to be an SSO. To demonstrate the effectiveness of this assumption, we can make an order-of-magnitude calculation by conservatively assuming a tangential velocity $v_t = 1$ km/s for a relatively slow-moving asteroid \citep[e.g.,][]{sergeyev_million_2021}. At this $v_t$, an asteroid at 1 AU would cross a $2\arcsec$ arc in $\sim$0.5 hours, an asteroid at 10 AU would cross a $2\arcsec$ arc in $\sim$4 hours, and an SSO at 100 AU would cross a $2\arcsec$ arc in $\sim$40 hours. This time is inversely proportional to the velocity, so for a faster, more typical $v_t \approx 8$ km/s asteroid at 10 AU \citep{sergeyev_million_2021}, it would cross a $2\arcsec$ arc in $\sim 0.5$ hours. 

To check if a candidate is associated with an SSO, we compare the candidate coordinates to the MPCs database of asteroid ephemerides. We do this calculation in two steps. First, we use the {\tt kete} package \citep{dahlen_kete_2025} to rapidly compute the locations of SSOs at the time of first detection of a candidate, assuming one-body dynamics. For all SSOs within $10^\circ$ of the candidate, we compute the full N-body position of the SSO at the time of the first candidate detection. If any of the computed positions of SSOs are within $25\arcsec$ of the candidate\footnote{The crossmatch radius for SSOs is set larger than other crossmatching because of numerical uncertainty in the orbital calculations used.}, then we flag the candidate as a known SSO and set the score to 0.

\subsection{Nuclear Offset Score}\label{sec:nuc-offset-score}
This score is used solely to score AGN flares from BBH events and quantifies the distance of a transient from the nucleus of a host galaxy. The score is given by
\begin{equation}
    S_{\rm NO} = \mathrm{max}\left[0.1, \frac{\sigma}{\sigma + \delta}\right]\;, \label{eq:score-nuclear-ofset}
\end{equation}
where $\sigma$ is the radius of the nucleus and $\delta$ is the nuclear offset. In practice, to compute this score we must consider the typical astrometric uncertainty of all-sky surveys, which we assume to be $\lesssim2\arcsec$, and how it compares to a fiducial nuclear size scale of $\approx0.5\,{\rm kpc}$, representative of the order-of-magnitude estimates in the literature \citep[e.g.,][]{2003ApJ...597..768S}. For nearby sources ($\rm D\lesssim52$\,Mpc) where a survey's astrometry is more precise than the nucleus size, $\sigma=0.5\,{\rm kpc}$, and $\delta$ is the projected offset in kpc. Otherwise, when the survey's astrometry is less precise than the nucleus size, we use $\sigma=2\arcsec$, and $\delta$ is the projected offset in arcseconds.  

\subsection{Classification Scoring}\label{sec:class-score}
We also use the presence of a TNS classification to inform our scoring. If a transient is classified as a TDE or SN\,Ia on TNS, then we set the classification score $S_{\mathrm{cls},T}=0$, regardless of the transient type $T$ since neither EM transient is expected to be a GW counterpart. For other SNe classifications (including SLSN), we set the $S_{\mathrm{cls},T}=0$ when $T$ is a KN or AGN-flare from a BBH merger. However, since collapsars are thought to be the progenitors of KN-in-SN and super-KN, we set $S_{\mathrm{cls},T}=1$ when scoring transients as SSM counterparts. If the classification is unknown, or another classification not mentioned here, we set $S_{\mathrm{cls},T}=1$. If a transient is re-classified on TNS, $S_{\mathrm{cls},T}$ automatically updates accordingly.

\subsection{Photometry Scoring}\label{sec:phot-score}

\begin{deluxetable*}{ll|ccccc}
\tablecaption{Score Factors for Computing Photometry Subscores}\label{tab:photom-metrics}
\tablehead{
\colhead{GW Event Type} &
\colhead{EM Signature} & 
\colhead{$t_{\mathrm{GW}} - t_0$} & 
\colhead{$L_{\mathrm{peak}}$} &
\colhead{$t_{\mathrm{peak}} - t_{\mathrm{GW}}$} & 
\colhead{$\Delta m$} & 
\colhead{$Z_{\rm flare}$} \\[-8pt]
\colhead{} &
\colhead{} & 
\colhead{[days]} & 
\colhead{$[\mathrm{erg~s^{-1}}]$} &
\colhead{$[\mathrm{days}]$} & 
\colhead{$[\mathrm{mag~day^{-1}}]$} & 
\colhead{}
} 
\startdata
BNS/NSBH/SSM & KN & $\leqslant0$ & $< 10^{43}$ & $< 4$ & $>0.1$ & --  \\
SSM & KN-in-SN\tablenotemark{\dag} & $<1$ & $5\times10^{41} \rightarrow 10^{44}$ & $< 35$ & $-2.0 \rightarrow +0.1$ & -- \\
SSM & super-KN\tablenotemark{\ddag} & $<1$ & $10^{41}\rightarrow10^{43}$ & $10\rightarrow70$ & -- & -- \\
BBH & AGN-flare & -- & -- & -- & -- & \autoref{eq:agn-flare-sig} \\
\enddata
\tablecomments{Constraints on photometry metrics are based on a review of the literature on each type of EM transient. The metrics include (1) the GW event trigger date minus the first detection of the candidate EM counterpart ($t_{\mathrm{GW}} - t_0$), which is used as the threshold for selecting photometry for checking for pre-detections, the peak luminosity ($L_{\rm peak}$), the light curve rise time ($t_{\rm peak} - t_{\rm GW}$), and the decay rate ($\Delta m$). A positive $\Delta m$ indicates fading. This table is adapted from \vieira26.}
\tablenotetext{\dag}{\cite{metzger_fragmentation_2024} and \citet{chen_gravitational_2025}}
\vspace{-5pt}
\tablenotetext{\ddag}{\cite{siegel_super-kilonovae_2022}}
\vspace{-15pt}
\end{deluxetable*}

\begin{figure}
    \centering
    \includegraphics[width=\linewidth]{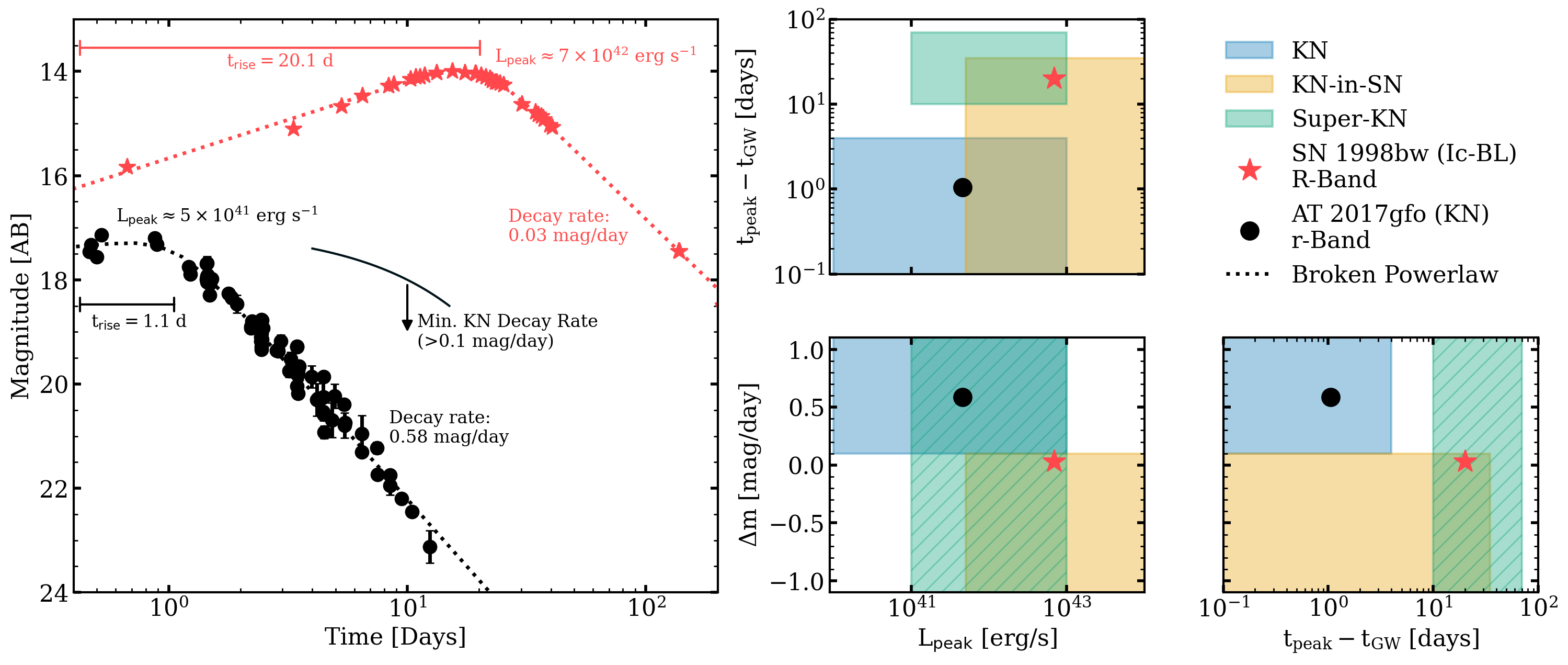}
    \caption{{\bf Metric-based photometry scoring algorithm.} {\it Left:} The $r$/$R$-band light curves of the KN AT\,2017gfo \citep[black;][]{villar_combined_2017} and SN\,Ic-BL 1998bw (red; \citealt{mckenzie_late-time_1999, sollerman_sn_2000}; data curated by \citealt{guillochon_open_2017} and accessed via OTTER; \citealt{franz_python_2026, franz_open_2026}). The dotted lines show a simple broken powerlaw $\chi^2$ fit to the data, mimicking our approach to modeling the light curves in real time. For our $\chi^2$ fit to AT\,2017gfo, we bin the data in log time to a 0.05 dex cadence to downsample the dataset and mimic the public light curve available in real time. We annotate the figure with the metrics used for scoring, derived from the broken powerlaw fits. {\it Right:} A corner plot showing the ranges of parameters deemed acceptable for each model, which are specified in Table \ref{tab:photom-metrics}. The super-KN model is hashed out for the decay-rate metric because it is unconstrained and treated as $-\infty \rightarrow\infty$. The metrics from our $\chi^2$ fit to the $r$/$R$-band light curves are shown as points on the corner plot. This plot demonstrates that AT\,2017gfo lies in the KN parameter ranges, whereas the Ic-BL SN\,1998bw lies in the KN-in-SN and super-KN metric ranges.}
    \label{fig:metric-phot-scoring}
\end{figure}

\subsubsection{BNS, NSBH, and SSM GW Events}

The photometry scoring is largely based on the expected transient counterpart to a PLE. For all transients, we provide a generic method for computing metrics describing the light-curve evolution, including (1) maximum luminosity, (2) decay rate, (3) rise time, and (4) pre-detections. This metric-based photometry-scoring algorithm is summarized in \autoref{fig:metric-phot-scoring}, where expectations for metrics are described in Table~\ref{tab:photom-metrics}. For this metric-based scoring, we only consider optical filters, including the standard SDSS filters \textit{gri}, the standard Johnson-Cousins filters \textit{BVRI}, the ATLAS orange and cyan filters, the Pan-STARRS wide filter, and the Gaia $G$-band. We consider an observation a detection if it is $\geqslant 3\sigma$ and not from ATLAS or ZTF FP. If an observation is from FP, we only consider it a detection if it is $\geqslant 5\sigma$, as FP tends to contain spurious points unrelated to a transient when using a simple $\geqslant 3\sigma$ threshold. 

Metric (1) is computed by converting the brightest observed magnitude to a luminosity using a distance assumed from a similar algorithm to the one outlined in \autoref{sec:host-galaxy-assoc-and-dist} and \autoref{fig:host-dist-score}. The only difference from \autoref{fig:host-dist-score} is that if there are no host galaxies identified, we use the GW distance. Metrics (2) and (3) are computed using either a powerlaw (PL) or broken powerlaw (BPL) $\chi^2$ fit to the publicly available light curve (\autoref{fig:metric-phot-scoring}). For metric (2) we then convert the PL index to an average decay rate in units mag/day to compare with expectations from the literature. The  PL vs. BPL fit is chosen based on the Akaike Information Criterion (AIC; \citealt{akaike_new_1974}). Finally, metric (4) discounts candidates with three or more $5\sigma$ detections within a 10 day window prior to the GW detection (minus one day, for KNe-in-SNe and super-KNe). 

Color information is currently not computed during this generic photometry scoring as the public light-curve information is generally not sampled well enough at multiple filters to determine the color evolution. However, future versions of TROVE could expand upon the current light-curve metrics to also include the color, as the color evolution can be an essential distinguishing factor for some transients. 

Anytime a KN may be an expected counterpart (e.g., BNS, NSBH, or SSM GW events\footnote{And also gamma-ray bursts in future versions of the TROVE.}) we also use the \knscorer\ code to derive a photometry score \citep{darc_kilonovascorer_2026}. \knscorer\ uses a prior predictive framework to compute a similarity score between a KN model grid and the available candidate light curve. In particular, \knscorer\ is optimized for selecting candidates consistent with KNe from sparse, early candidate light curves. We refer the reader to \citet{darc_kilonovascorer_2026} for more details. By providing both metric-based and the \knscorer\ photometry scoring algorithms, we allow the user to choose between model-agnostic and model-dependent scoring algorithms.

\subsubsection{BBH GW Events}\label{sec:phot-vetting-bbh}
\begin{figure}
    \centering
    \includegraphics[width=\linewidth]{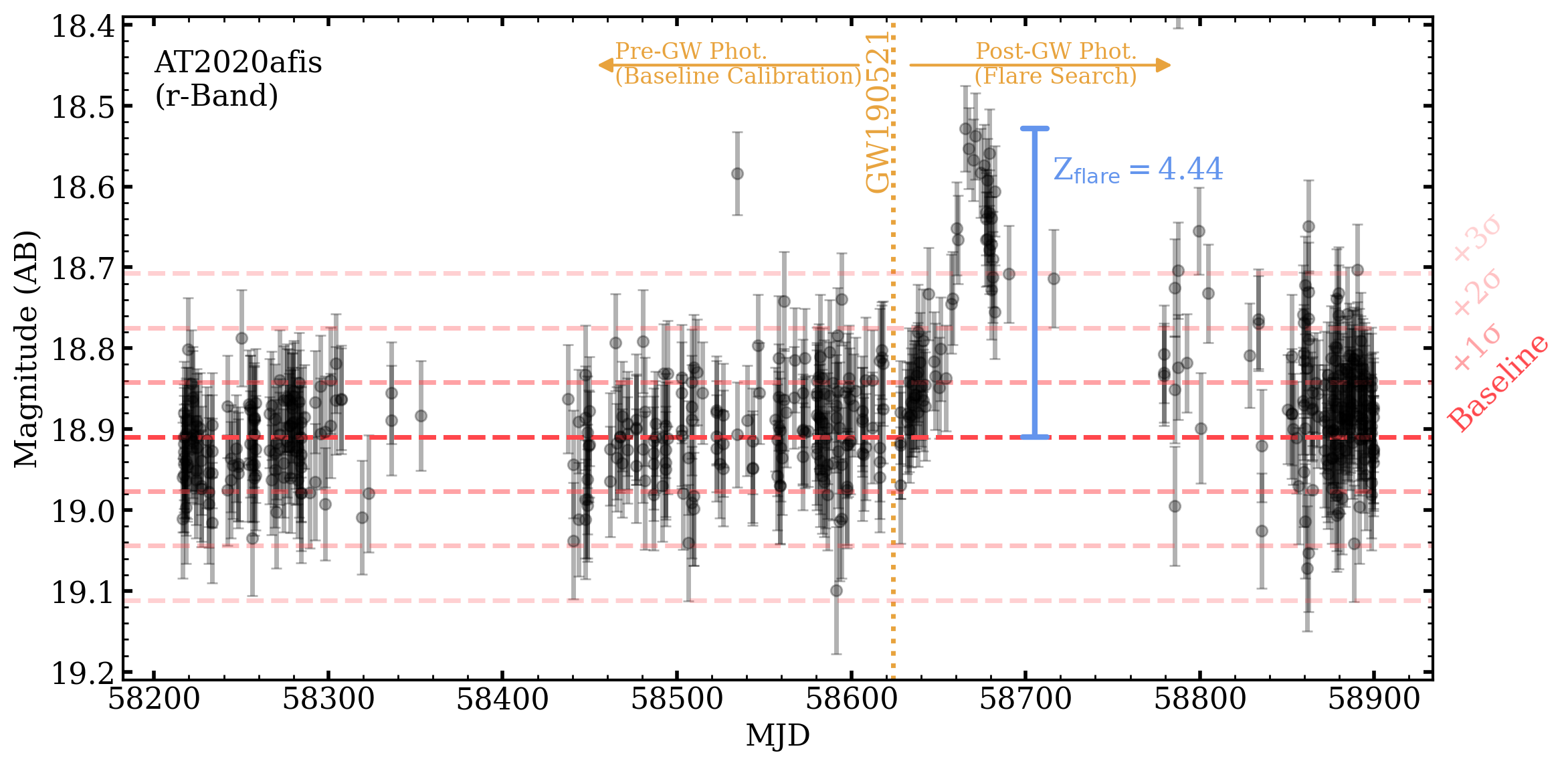}
    \caption{{\bf AGN-flare search algorithm.} We show the ZTF $r$-band light curve \citep{masci_zwicky_2019} for AT\,2020afis (ZTF19abanrhr), a proposed counterpart AGN flare to GW\,190521 \citep{graham_candidate_2020}, labelled with the metrics used for AGN-flare photometry scoring. The orange line shows the split into pre- and post-GW photometry, used for baseline calibration and the flare search, respectively. The red dashed lines show the estimated AGN baseline. The blue bracket represents the significant detection of an AGN-flare above the baseline following the GW event, in agreement with \citet{graham_candidate_2020}.}
    \label{fig:agn-phot-scoring}
\end{figure}

Generally, BBH mergers are not expected to produce an EM counterpart, except in models where the merger occurs in an AGN disk and produces an AGN flare \citep[e.g.,][]{mckernan_ram-pressure_2019, tagawa_shock_2024, rodriguez-ramirez_optical_2024, rodriguez-ramirez_optical_2025}. These models allow for a broad parameter space that observations cannot constrain. Furthermore, many of the models depend on parameters that are not measurable in real time from observations (e.g., the kick velocity). Therefore, rather than rely on a light-curve model, we search in the 400 days \citep[motivated by models, e.g.,][]{tagawa_shock_2024, rodriguez-ramirez_optical_2024, chen_electromagnetic_2024} after the GW for an AGN flare that significantly deviates from the baseline historical variability of that AGN \citep[e.g., following][]{darc_long-term_2025, darc_long-term_2026_GW240413p}.

The method for detecting a significant AGN flare above the historical baseline is shown in \autoref{fig:agn-phot-scoring}. For each BBH candidate counterpart, we split the photometry, excluding upper limits, into pre- and post-GW detection. Given that AGN are known to have intrinsic variability, the pre-merger photometry is used to determine the baseline of this variability in each band by using the median and median absolute deviation (MAD) because of their robustness to outliers. Assuming the AGN variability is normally distributed about the median\footnote{In some cases, this may be a flawed assumption given that AGN flares are typically modeled as damped random walks from the baseline rather than independent flares  \citep[e.g.,][]{kelly_are_2009, macleod_modeling_2010}.}, the mean ($\mu$) can be taken as the median and the standard deviation $\sigma_{\rm AGN}$ is the maximum of $1.4826\times{\rm MAD}$ and the median pre-photometric error ($\sigma_{\rm pre}$). This ensures that $\sigma_{\rm AGN}$ cannot fall below the measurement error itself.

To quantify both the intrinsic scatter and uncertainty on each photometry point, $\sigma_i$, we define an effective uncertainty $\sigma_{f,i} = \sqrt{\sigma_{\rm AGN}^2 + \sigma_i^2}$. The magnitude of each post-photometry point ($m_i$) is then assigned a z-score per band, $Z_i = (\mu - m_i)/\sigma_{f,i}$, to measure the deviation from the intrinsic variability of the AGN.
To limit the influence of spurious outliers on the scoring, after computing $Z_i$ for each individual post-photometry point, we smooth the $Z_i$ evolution by binning it at a 1-day cadence and computing the median $Z$. 

However, for an infrequently observed candidate, binning observations within $\pm 0.5$ days will not remove spurious detections, so we also require that neighboring observations are consistent with an overall flaring behavior. When the neighboring observations are within 5 days of a detection, they are paired together and the significance is determined by $Z_n = \min(Z_n,\max(Z_{n-1}, Z_{n+1}))$, where $Z_n$ is the observation, and $Z_{n\pm1}$ are its neighboring observations within 5 days of $Z_n$. If there are no neighboring observations within 5 days, the observation is scored on its own. The 5-day limit is chosen as it is smaller than the shortest predicted flare durations, $\mathcal{O}(10-100)$ days \citep{tagawa_shock_2024, mckernan_ram-pressure_2019, rodriguez-ramirez_optical_2024, chen_electromagnetic_2024}. Even though this may remove some detectable flares, it substantially improves outlier rejection and lowers our false-positive rate when validating against the nuclear flares found in \citet{he_systematic_2026}.

The flare significance, $Z_{\rm flare}$ (see \autoref{fig:agn-phot-scoring}), is the maximum $Z_i$ over all epochs and bands, and then converted to an AGN flare photometry score ($S_{\rm phot,T(AGN\,flare)}$) between 0.1 and 1 using the standard normal CDF $\Phi$,
\begin{equation}
  S_{\rm phot,T(AGN\,flare)} = 0.1 + 0.9\times\Phi\left(\frac{Z_{\rm flare} - 3.25}{0.8125}\right)\;, \label{eq:agn-flare-sig} 
\end{equation}
where the numbers are chosen to maximize the recovery of nuclear flares found in \citet{he_systematic_2026}. 

\section{Ranking Candidate Counterparts to GW Events}\label{sec:scoring}

In the following subsections, we consider different types of GW events that have different expected electromagnetic counterparts. For each, we explain how each subscore contributes to the total score $S_T$. In particular, we discuss the components of the $S_{{\rm other},T}$ factor (\autoref{eqn:overallscore}). All subscores are defined in \autoref{tab:subscore-summary}.

\subsection{BNS and NSBH Merger GW Events}\label{sec:bns-nsbh-kn}
To rank candidate KNe following a BNS/NSBH merger, we follow \franz25 such that $S_{{\rm other,T(KN)}} = S_{{\rm AGN,T(KN)}} \times S_{\mathrm{phot,T(KN)}} \times S_{\mathrm{cls,T(KN)}}$. We use the $S_{{\rm AGN,T(KN)}}$ score to discount candidates associated with AGN. If a candidate is not associated with an AGN then $S_{{\rm AGN,T(KN)}}=1$. If a candidate is within $2\arcsec$ of an AGN, then it is probably an AGN flare rather than a KN, and we decrease the score by assigning $S_{{\rm AGN,T(KN)}}=0.1$. If the candidate has been classified as a SN, TDE, or SLSN on TNS it receives a classification score $S_{\mathrm{cls,T(KN)}}=0$, otherwise $S_{\mathrm{cls,T(KN)}}=1$. 

To calculate $S_{\mathrm{phot,T(KN)}}$, the user can choose whether to use \knscorer\ or the metric-based photometry scoring method. If the user chooses to use \knscorer, then the result of that code becomes $S_{\mathrm{phot,T(KN)}}$. If, instead, the user chooses to use the metric-based photometry scoring method, $S_{\mathrm{phot,T(KN)}} = s(\mathrm{predet.};\;t_{\rm GW} - t_0) \times s(L_{\rm peak}) \times s(t_{\rm peak} - t_{\rm GW}) \times s(\Delta m)$, where $s(x)$ is a step function that maps input $x$ to 0.1 if the parameter does not match the metric ranges provided in Table~\ref{tab:photom-metrics}, and to 1 if the parameter does match the metric ranges. 

\subsection{SSM GW Events}
SSM GW events are exciting as their progenitor pathway and expected EM counterpart is unknown. For TROVE scoring, we follow \vieira26 and consider three types of potential EM counterparts: KN, super-KN, and KN-in-SN. For KN, we follow the same algorithm as described in \autoref{sec:bns-nsbh-kn} for BNS/NSBH mergers. For both $S_{{\rm other,T(KN-in-SN)}}$ and $S_{{\rm other,T(super-KN)}}$ we consider the subscores $S_{{\rm AGN}, T}$, $S_{\mathrm{cls},T}$, and $S_{{\rm phot},T}$. 

For both super-KN and KN-in-SN we discount AGN by setting $S_{\rm AGN,\,T(super-KN)} = S_{\rm AGN,\,T(KN-in-SN)} = 0.1$ if the candidate is within $2\arcsec$ of an AGN (see \autoref{sec:agn-catalogs}), otherwise $S_{\rm AGN,\,T(super-KN)} = S_{\rm AGN,\,T(KN-in-SN)} = 1$. Super-KN and KN-in-SN are both expected to follow the discovery of a stripped-envelope SN \citep{metzger_fragmentation_2024, chen_gravitational_2025, siegel_super-kilonovae_2022}. Therefore, we set the classification score $S_{\rm cls,\,T(super-KN)} = S_{\rm cls,\,T(KN-in-SN)} = 0.1$ if the candidate is classified as a SN Ia or TDE on TNS. Otherwise, if the candidate is unclassified or classified as a core-collapse SN or SLSN, we do not discount it and instead assign $S_{\rm cls,\,T(super-KN)} = S_{\rm cls,\,T(KN-in-SN)} = 1$. 

For $S_{{\rm phot},T}$ we use the metric-based photometry scoring method. Using the step function $s$ defined in \autoref{sec:bns-nsbh-kn}, $S_{\mathrm{phot},T(KN-in-SN)} = s(\mathrm{predet.};\;t_{\rm GW} - t_0) \times s(L_{\rm peak}) \times s(t_{\rm peak} - t_{GW}) \times s(\Delta m)$, where the parameters are compared against the ranges provided in Table~\ref{tab:photom-metrics}. For super-KN, $\Delta m$ is poorly constrained in the literature; we therefore instead use $S_{\mathrm{phot},T(super-KN)} = s(\mathrm{predet.};\;t_{\rm GW} - t_0) \times s(L_{\rm peak}) \times s(t_{\rm peak} - t_{GW})$.

\subsection{BBH GW Events}
A possible optical electromagnetic counterpart to a BBH merger in an AGN disk is an AGN flare. To search for AGN flares following a BBH merger, we ingest transients reported to TNS or by the brokers within the BBH localization and search for nuclear flares in galaxies with AGN. For the AGN flare search, we use $S_{\rm other, T(AGN\,Flare)} = S_{\rm AGN,T(AGN\,Flare)} \times S_{\rm cls, T(AGN\,Flare)} \times S_{\rm NO, T(AGN\,Flare)} \times S_{\rm phot, T(AGN\,Flare)}$. $S_{\rm AGN, T(AGN\,Flare)}$ is 1 if the candidate is associated to an AGN or 0.1 otherwise (\autoref{sec:vs-agn-vetting-method}). The $S_{\rm cls, T(AGN\,Flare)}$ is zero for any candidates classified as SN, TDE, or SLSN on TNS, and 1 otherwise. $S_{\rm phot, T(AGN\,Flare)}$ scores the flaring activity of the transient within 400 days of the BBH merger (\autoref{sec:phot-vetting-bbh}). The $S_{\rm NO, T(AGN\,Flare)}$ scores the proximity of the candidate to an AGN nucleus, given by \autoref{eq:score-nuclear-ofset}. If there is no AGN, then $S_{\rm NO, T(AGN\,Flare)}$ is based on the offset from the host galaxy with the lowest $P_{\rm cc}$. 

We briefly acknowledge that a limitation of this approach is that we rely on either (1) brokers to report AGN flares or (2) optical surveys to report AGN flares to TNS. A complementary approach (see, e.g., \citealt{graham23_BBH-EM, darc_long-term_2025, zhu26_AGNflares_ZTF, mcpike26_McFACTSIV, bommireddy26}) to our procedure is to perform forced photometry on all cataloged AGN within the localizations of BBH mergers, and then search for exceptional flares in that forced photometry. Currently, this is not computationally feasible in real time given the latency from the forced photometry servers. We, therefore, defer implementation of this approach to a future version of TROVE.

\section{Validation \& Application to Historical Events} \label{sec:historical-events}

\subsection{Runtime Benchmarking}
\begin{figure}
    \centering
    \includegraphics[width=0.8\linewidth]{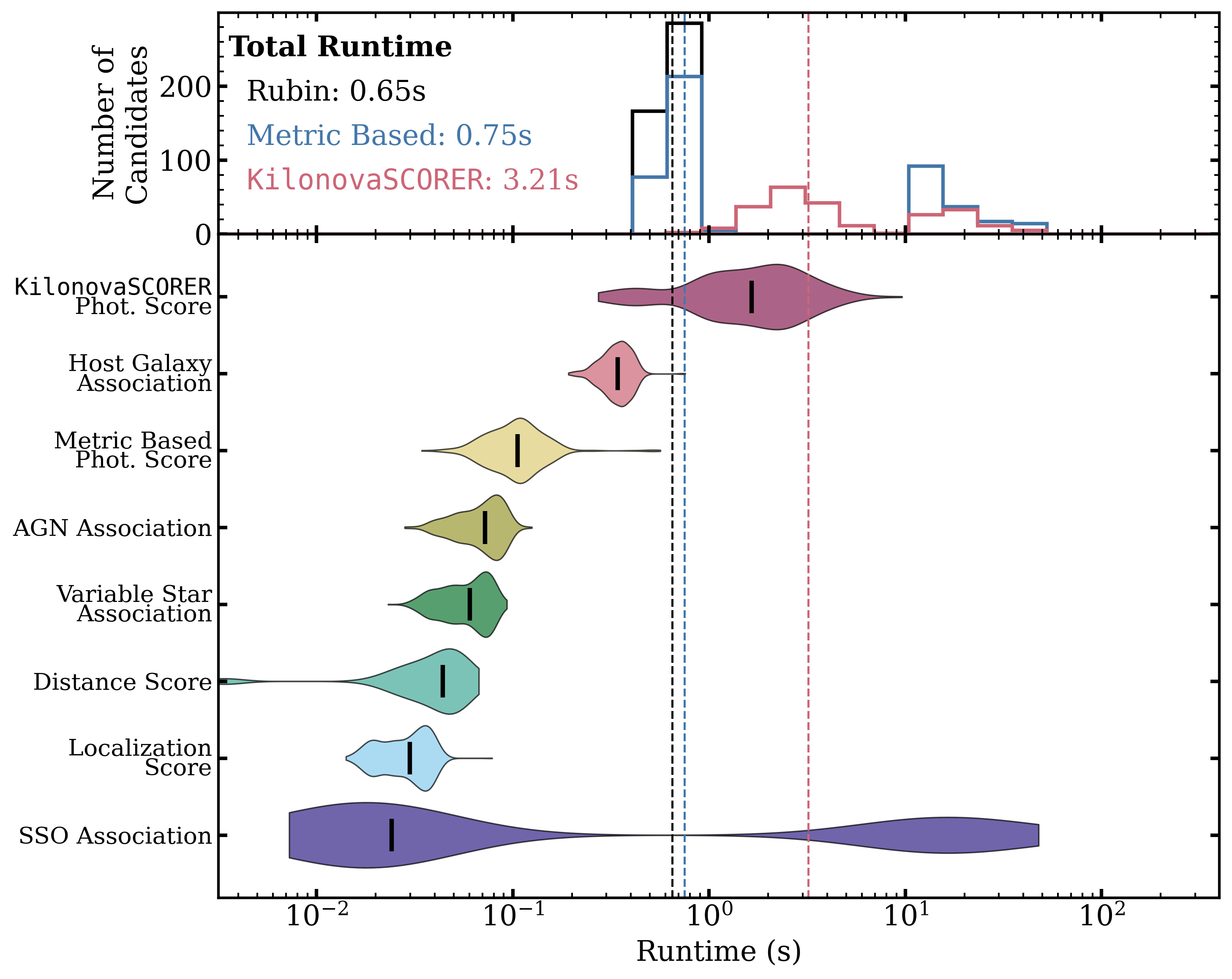}
    \caption{\textbf{Distributions of total runtimes (top) and runtimes for the calculation of each subscore (bottom).} The medians of the total runtime distributions are shown as vertical dashed lines. The SSO runtimes have a bimodal distribution since we only run the full SSO association algorithm for transients with only one photometric detection (e.g., \autoref{sec:sso-association}). For the total runtime we show three possibilities: (1) Rubin (black; no SSO association or \knscorer\ calculation in real time), (2) Metric based (blue; no \knscorer\ calculation in real time), and (3) \knscorer\ (red; no metric based photometry scoring). The runtime for vetting Rubin alerts will allow TROVE to vet the expected volume of alerts in real-time.}
    \label{fig:runtime}
\end{figure}

Each time we ingest a new transient to TROVE we must run many of our vetting algorithms and store the results. Rubin's LSST is expected to produce $\sim$$10$ million alerts per night \citep{hambleton_rubin_2023}. Assuming that LSST covers an average of 10,000 deg$^2$ per night, alerts are distributed uniformly across the sky, and a typical GW localization of $\sim1000$ deg$^2$, we assume that TROVE will need to compute the score for $\sim$$10\%$ of these alerts per night in the nights immediately following a GW event. Therefore, on a typical night, we conservatively assume that TROVE will need to score a million LSST alerts. TROVE must therefore maintain a median vetting runtime of $\sim$$0.04$\,s per alert to vet, score, and rank candidate counterparts in real time. Here, we benchmark this vetting process serially (on a single core) on the TROVE server and compare to the expected LSST alert rate. In practice, the TROVE server has 48 cores and we utilize those for running 65 vetting processes simultaneously.

For benchmarking, we split our KN scoring algorithm into eight steps: (1) localization scoring, (2) AGN association, (3) variable-star association, (4) SSO association, (5) host-galaxy association, (6) distance scoring, (7) metric-based photometry scoring, and (8) \knscorer\ photometry scoring. We then run the vetting, timing each step, on the 456 candidates associated with S\,251112cm. Our benchmarking results are in \autoref{fig:runtime}. 

The most time-limiting step, with a median $\sim$$10\times$ longer than other steps, is running \knscorer. In the case of LSST alerts, this problem is addressed by not running this step in real time on the LSST alert stream and instead running it upon user request. The next consistently most time-consuming step is the host-galaxy association, which has a median runtime of $\approx0.34$\,s. It is difficult to optimize this further as we are limited by the sheer size of some galaxy catalogs.

The next major runtime-limiting step is SSO association, as the $N$-body orbit propagation from the MPC ephemerides catalog is inherently slow. The runtimes for SSO association have a bimodal distribution: the lower distribution has a median runtime of $\sim$$0.02$\,s and the upper distribution has a median runtime of $\sim$$10$\,s. As outlined in \autoref{sec:sso-association}, we first check if the candidate has more than one $\geqslant$$5\sigma$ photometric detection and, if it does, do not perform the $N$-body calculation. This makes up the lower distribution of runtimes, whereas transients with only one detection that we run the full SSO association on make up the longer runtime distribution. Since LSST labels alerts in real time if they are consistent with an SSO, we do not run this time-consuming step on LSST alerts. 

We also asynchronously query ATLAS FP and TNS photometry for each new candidate. We do not benchmark the runtime of these steps here since they are limited by the TNS API cooldown period and ATLAS FP queue, neither of which are within our control. Both are rate-limiting steps for our analysis, but for the small volume of transients reported to TNS, they are manageable. For LSST alerts, initial vetting and scoring is based solely on ZTF and LSST photometry. After we receive additional photometry from ATLAS and/or ZTF FP, we re-vet the candidate and update the photometry scores when appropriate.

The remaining scoring steps in \autoref{fig:runtime} have a median runtime of $\sim 0.3$\,s and do not contribute substantially by themselves to the total runtime. We therefore compute three possible \textit{total} runtimes (top panel of \autoref{fig:runtime}): (1) All scoring methods except for \knscorer\ and SSO association (``Rubin''), (2) All scoring methods except for \knscorer\ (``Metric Based''), and (3) All scoring methods except for the metric-based photometry scoring (``\knscorer''). Median runtimes are 0.65\,s, 0.75\,s, and 3.21\,s, respectively. The longer runtime of \knscorer\ exemplifies the utility of simple metric-based, rather than model-based, photometry scoring for real-time analyses.

Finally, we compare the ``Rubin'' total time to the anticipated Rubin alert rate using the median 0.65\,s total runtime of the ``Rubin'' scoring method. In practice, we are running 64 worker processes in parallel, giving an average runtime of $\sim$$0.01$\,s per alert, sufficient to score LSST alerts in real time.

\subsection{Test on a real BNS Counterpart: AT\,2017gfo \& GW\,170817}

As the only confirmed KN counterpart to a GW event, we assess the performance of TROVE on AT\,2017gfo, the counterpart to GW\,170817. We obtain all photometry from the Open Astronomy Catalog \citep[OAC;][]{guillochon_open_2017}. Using all available photometry from 0 to 10 days, AT\,2017gfo receives an overall KN score using light curve metrics of 0.24. The overall score is 0.11 when using \knscorer. These scores are not 1.0 because $S_{\mathrm{2D}} = 0.24$ for AT\,2017gfo given its position in the extremely tight (by GW standards, including into O5) localization region, though all other subscores are high. These scores differ from those in \franz25~and \vieira26~as those works use only the first available skymap rather than the more refined skymap released at $\sim$$0.5$ days. The fact that these scores are not 1.0 highlights an important point: scores need not be $\sim$$1.0$ for candidates to merit follow-up. For tight localization regions, few candidates will lie at the highest-probability points in the skymap, but one of these candidates may still be the true counterpart. We also emphasize that the absolute values of scores are not necessarily meaningful and caution against comparing scores for candidates across different GW events. Scores are only meaningful in relation to each other for a given single GW event; a candidate's ranking compared to others should guide follow-up.

The overall score of AT\,2017gfo does not evolve strongly with time or the acquisition of more data. The metric-based light curve score is 1.0 and does not evolve up to 10 days. \knscorer~photometry scores vary between 0.47 and 0.63 over this period, peaking at 1.75 days, such that overall scores vary from 0.11 to 0.15 using \knscorer. We also test the impact of leaving out observations from one telescope at a time, at epochs from 0 to 10 days, to see whether any one telescope's observations are critical in setting scores. Scores again remain stable at all epochs, showing no difference for light curve metric-based scores and differences of just $\sim$$0.02$ for \knscorer. The stability of these scores speaks to the wealth of photometry for AT\,2017gfo; much of it is redundant. However, this availability of redundant photometry is not the norm and will not be the norm for future candidates. AT\,2017gfo is also unique as it was clearly identified as the true counterpart within just $\sim$$12$ hours of GW\,170817. For most GW events, many dozens or hundreds of candidates exist. We apply TROVE to these more typical GW events with multiple candidates and sparse photometry in the next section (\autoref{ssc:injections}).

\begin{figure}
    \centering
    \includegraphics[width=0.45\linewidth]{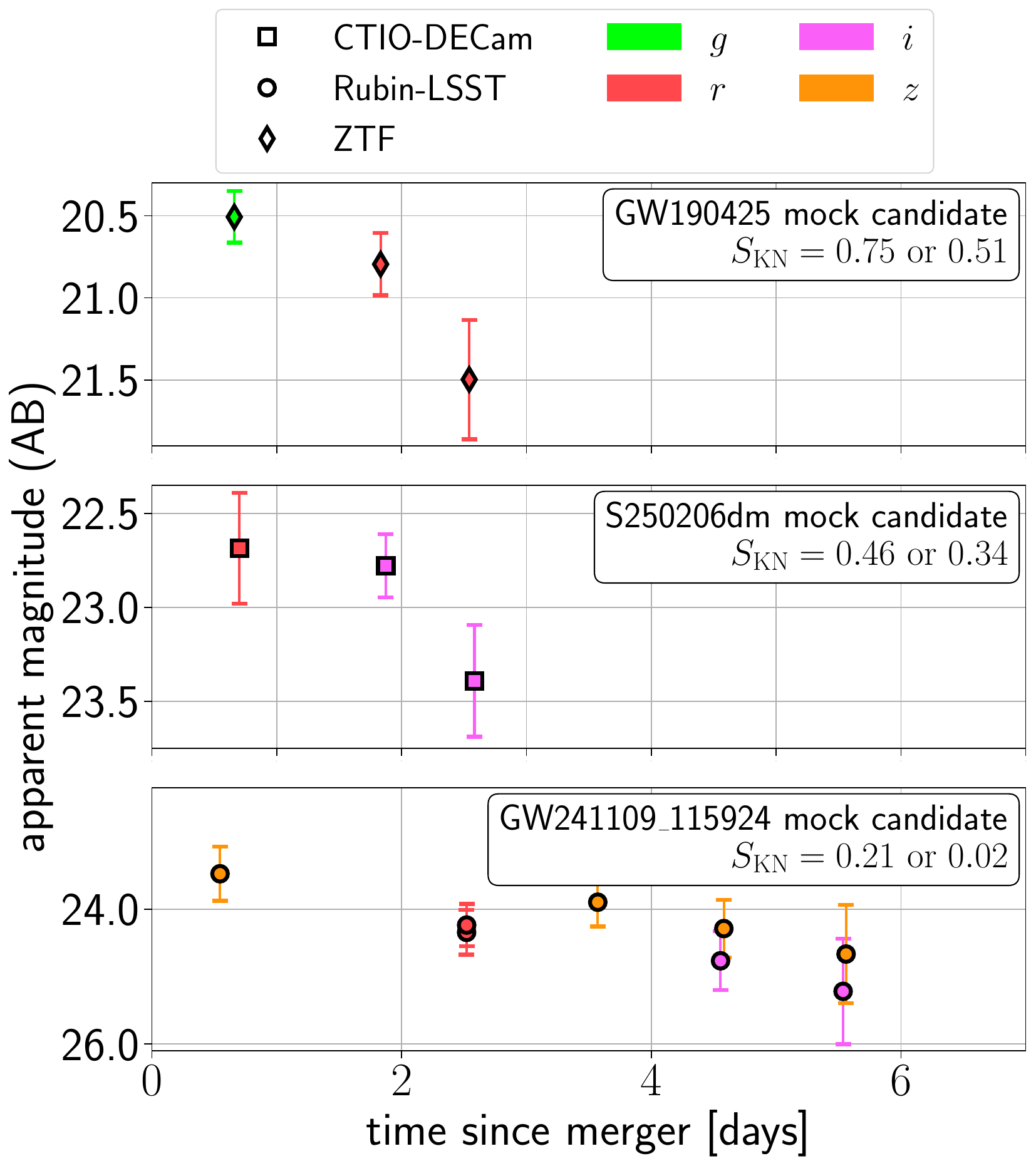}
    \includegraphics[width=0.44\linewidth]{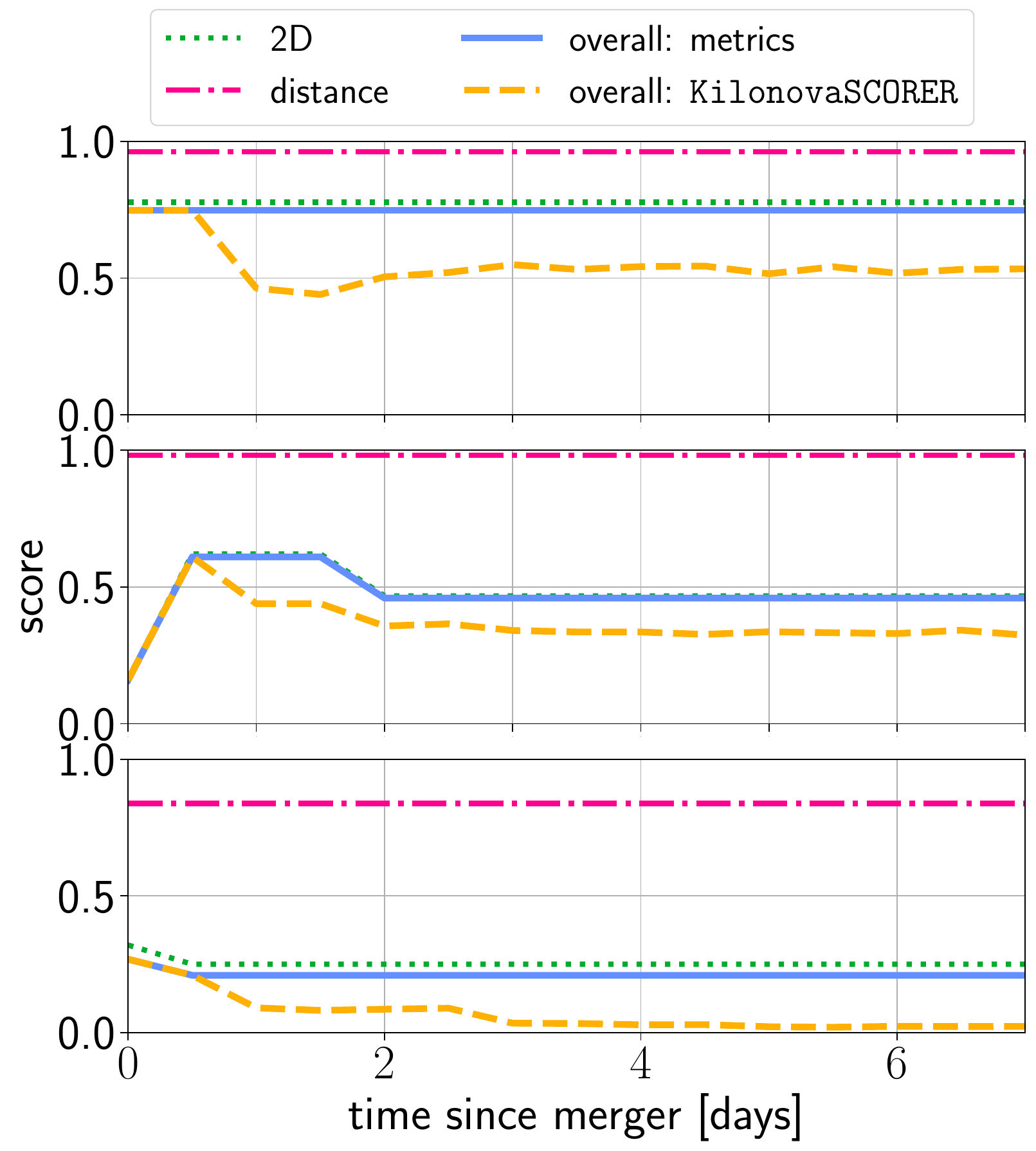}
    \caption{\textbf{Light curves (left) and scores with time (right) for mock candidate counterparts.} All mock KNe follow the two-component KN of \citet{villar_combined_2017}, synthesized with \texttt{redback} \citep{sarin_redback_2024}. Candidates are annotated with their final KN score according to light curve metrics or \knscorer. \textit{Top row:} Mock ZTF light curve and scores for a KN counterpart to GW\,190425. \textit{Center row:} Mock DECam light curve and scores for a KN counterpart to S\,250206dm. DECam did not begin observing the localization region of S\,250206dm until $\sim$6 days post-merger \citep{hu_kilonova_2025}, but we envision a scenario in which observations began shortly after merger. \textit{Bottom row:} Rubin-LSST light curve and scores for a mock KN candidate counterpart to a GW\,241109\_115924-like event occurring on April 10th, 2030, generated using \texttt{lightcurvelynx} \citep{dai_lightcurvelynx_2026} to sample current Rubin-LSST observing plans. The plotted Rubin light curve includes marginal ($\sim$$2-3\sigma$) detections, but only $\geqslant$$3\sigma$ detections are used in scoring.}
    \label{fig:mock-lightcurves}
\end{figure}

\subsection{Injection Tests on Historical BNS \& NSBH Systems}\label{ssc:injections}

We further test TROVE by assessing our ability to recover synthetic KNe in the localization regions of other events for which no counterpart is known. We aim to answer the question: had a KN occurred in these events' localization regions, how would it have fared in comparison to other candidates? We use as our fiducial KN model a two-component blue + red KN \citep{villar_combined_2017}. Simulations are produced with \texttt{redback} \citep{sarin_redback_2024}. \autoref{fig:mock-lightcurves} shows the synthetic light curves and scores as a function of time for three mock candidates which we present below.

\subsubsection{GW\,190425}

GW\,190425 is the second BNS merger detected by LVK \citep{abbott_gw190425_2020}. It is distinguished from GW\,170817 by its more massive primary (high-spin prior; $m_1 = 1.61$--$2.52~M_{\odot}$), its greater luminosity distance of $159^{+69}_{-71}~\mathrm{Mpc}$ \citep{abbott_gw190425_2020}, and its much larger 50\% (90\%) localization region of 2806 (10,183) $\mathrm{deg}^2$ in its initial alert \citep{keinan_potential_2025}. This large localization region is due to the signal being recovered with high confidence in only one detector \citep{abbott_gw190425_2020,lvk_gcn24168_2019}. Such single-detector events are plausible in upcoming observing runs if events occur far beyond the reach of Virgo and KAGRA  \citep{abbott_prospects_2020} while one of two LIGO detectors is not operational. 

GW\,190425 was the target of substantial follow-up efforts \citep{Coughlin+19,Hosseinzadeh+19,Lundquist+19,keinan_potential_2025}. These efforts could have been better coordinated: more than five days after the merger, the search covered only about half of the localization probability, with some areas observed more than 100 times and others never observed \citep{keinan_potential_2025}. KN models for GW\,190425 suggest that a counterpart could have been detected in the fields that were observed deeply enough \citep{keinan_potential_2025}. 

We place a mock candidate counterpart at coordinates $25\arcsec$ ($\sim$$19~\mathrm{kpc}$ at a distance of $159~\mathrm{Mpc}$) from GLADE+ galaxy PGC127888, located within the localization region and at luminosity distance $109.3 \pm 1.3~\mathrm{Mpc}$. Synthetic light curves are generated and downsampled to cadences and depths that would be achieved by ZTF, which covered a significant fraction of the localization region ($46\%$ of the initial localization map and $21\%$ of the final localization map; \citealt{Coughlin+19}). Figure~\ref{fig:mock-lightcurves} shows the resultant light curve and scores with time. The mock candidate receives $S_{\rm 2D} = 0.78$ and $S_{\rm dist}=0.96$, based solely on automated host association. These contribute to overall final KN scores of 0.75 and 0.51 using light curve metrics and \knscorer~for photometry scoring, respectively, placing the candidate 1st among 119 candidates for both light curve metric and \knscorer-based scores. Only the \texttt{KilonovaSCORER} score evolves with time for this mock candidate. Owing its high rank, such a candidate would have received follow-up attention.

\subsubsection{S\,250206dm}\label{sec:250206dm-injection}

S\,250206dm is a currently unconfirmed candidate BNS or NSBH system (probabilities of 37\% and 55\%, respectively; \citealt{2025GCN.39175....1L, 2025GCN.39178....1L, 2025GCN.39184....1L, 2025GCN.39231....1L}). It is detected at $373 \pm 104~\mathrm{Mpc}$ with much tighter 50\% (90\%) localization regions than GW\,190425, spanning 38 (547) $\mathrm{deg}^2$ \citep{hu_kilonova_2025,frostig_winter_2025}. Follow-up was carried out by several teams \citep{hu_kilonova_2025,ahumada_ligovirgokagra_2025,frostig_winter_2025}. DECam covered $\sim$9\% of the sky probability and reached depths that constrain KN models similar to or brighter than AT\,2017gfo in the observed fields \citep{hu_kilonova_2025}. 

We therefore inject a mock candidate into a field observed by DECam at $56\arcsec$ ($\sim$$85~\mathrm{kpc}$ at $\sim$$370~\mathrm{Mpc}$) from NED-LVS galaxy WISEA J163346.69-700223.0, with photometric $z = 0.073 \pm 0.001$ ($333.0 \pm 4.3~\mathrm{Mpc}$), and synthesize a light curve with DECam depths and cadences. Figure~\ref{fig:mock-lightcurves} shows the resultant light curve and scores with time. The candidate receives final $S_{\rm 2D} = 0.46$ and $S_{\rm dist}=0.98$, and overall KN scores of 0.46 and 0.33 using light curve metrics and \knscorer, respectively. The candidate is thus ranked ninth out of 93 candidates when using light curve metrics for $S_{\rm phot,T}$, or first out of 93 when using \knscorer\ for $S_{\rm phot,T}$. The overall score based on the \texttt{KilonovaSCORER} photometry subscore evolves with time, as expected as new photometry is obtained, but overall scores also evolve due to the release of a new localization map at early times. Overall, such a candidate would have certainly received follow-up attention.

\subsubsection{\texorpdfstring{GW\,241109\_115924}{GW 241109-115924}}

GW\,241109\_115924 was initially reported with a 62\% probability of being an NSBH merger and a 38\% probability of being a BBH merger, and a sizeable 90\% localization region of 10,353~$\mathrm{deg}^2$ \citep{lvk_gcn38142_2024}. Updated parameter estimation found that the probability of at least one component being a neutron star (\texttt{HasNS}) was less than 1\%, and slightly shrank the 90\% localization to 10,138~$\mathrm{deg}^2$ \citep{lvk_gcn38149_2024}. The event is now confirmed as a BBH merger at $600^{+230}_{-290}~\mathrm{Mpc}$, with component masses $7.3^{+2.8}_{-1.1}$ and $5.14^{+0.90}_{-1.26}~M_{\odot}$ \citep{lvk_gwtc50_2026,gwosc_gwtc50_2026}, but it was the subject of considerable follow-up in search of a KN when it was initially reported. During IR1 and O5, most candidates, and especially candidate counterparts to such distant GW events, will likely come from Rubin-LSST. Target-of-opportunity (ToO) efforts or regular surveying by Rubin might have achieved sufficient depths to observe a KN counterpart to this event. We therefore conduct the following experiment: Would a KN counterpart to a GW\,241109\_115924-like GW event in IR1 or O5, detected by Rubin, fare well in TROVE? 

We inject a mock candidate at $11\arcsec$ ($\sim$$25$ kpc at $\sim$$600$ Mpc) from NED-LVS galaxy WISEA J185310.74-281148.6 with photometric $z = 0.063 \pm 0.001$. According to current plans, Rubin will visit this field in the course of regular surveying around April 10th, 2030, during O5. We use \texttt{lightcurvelynx} \citep{dai_lightcurvelynx_2026}~to simulate 100 light curves as would be observed by Rubin if our KN occurred at this time and place. The median of these simulations and scores with time are shown in \autoref{fig:mock-lightcurves}. The light curve would have an even richer cadence if the field was further targeted by Rubin ToO observations \citep{andreoni22_VRO_ToO}. 

Such a candidate would receive $S_{\mathrm{2D}} = 0.25$ and $S_{\mathrm{dist}} = 0.97$ with respect to the GW event's localization volume and overall KN scores of 0.21 and 0.02 using light curve metrics and \knscorer, respectively. Although Rubin would surely generate many more candidates, among 94 counterparts to GW\,241109\_115924 in TROVE, such a candidate would rank eighth using light curve metrics, or second using \knscorer. The high rank of the candidate despite what may seem like an intuitively ``low'' score again affirms the importance of rank rather than the absolute value of the score. As with the mock candidate for S\,250206dm, the time evolution of overall scores is shaped in part by the evolving 2D score with the release of a new localization region, and \texttt{KilonovaSCORER} photometry scores evolve with time. 

Such candidates will likely receive follow-up attention in the GW-Rubin era, as intended. TROVE indicates that the putative host galaxy is also found in GLADE+ (with photometric $z = 0.06 \pm 0.02$) and PS1 STRM (PSO J283.2948-28.1968; with photometric $z = 0.18 \pm 0.01$), motivating a spectroscopic measurement of the host's redshift in this hypothetical scenario.

\subsection{Test on a BBH System: GW\,190521}
The most prominent proposed AGN flare counterpart to a BBH merger is AT\,2020afis (ZTF19abanrhr), a candidate counterpart to GW\,190521 \citep{graham_candidate_2020}. AT\,2020afis was discovered by ZTF as ZTF19abanrhr and not reported as a transient in TNS, but Pan-STARRS later reported the same transient as AT2020afis at a much later date \citep{chambers_TNS_AT2020afis}. We manually ingest this candidate into TROVE along with its ZTF DR24 photometry \citep{masci_zwicky_2019}. By running the AGN flare vetting procedure on this candidate, we find that $S_{\rm NO} = 0.92$, since the source is only $0.25\arcsec$ from SDSS J124942.30+344928.9, an AGN cataloged in Milliquas. Compared to a baseline from 639 pre-merger detections, the flare reaches a flare significance metric of $Z_{\rm flare}\approx4.4$ (\autoref{fig:agn-phot-scoring}), resulting in $S_{\rm phot, T(AGN\,Flare)}=0.90$. This is consistent with \citet{graham_candidate_2020}, who found that the flare occurred $\sim$$50$ days after the merger. In summary, $S_{\rm AGN, T(AGN\,Flare)} = 1$, $S_{\rm C, T(AGN\,Flare)} = 1$, $S_{\rm dist} = 0.96$ (using the redshift $z=0.4388$ from DESI),  and $S_{\rm 2D} = 0.20$, resulting in a final score $S_{\rm T(AGN\,Flare)} = 0.16$.

The flare is significant and corroborated by neighboring nights (\autoref{fig:agn-phot-scoring}), the host is a cataloged AGN, the candidate is close to the nucleus of its associated AGN, and the distance of the associated AGN matches the distance to the BBH merger. Similar to AT\,2017gfo, the final score is suppressed entirely by the 2D localization score factor. This score suggests that our approach will promote promising candidates, though further testing of the algorithm is required and it is challenging to assess whether the algorithm is performing as expected since there are no unambiguous BBH-induced AGN flares.

\section{Conclusions \& Future Plans}\label{sec:conclusions}

We present the Multimessenger Treasure TROVE, a Tool for Rapid Object Vetting and Examination. TROVE performs automatic vetting and scoring of EM transients associated with poorly localized multimessenger events, i.e., candidates. By computing scores for all candidates, TROVE ranks potential counterparts automatically. TROVE is thus a tool to help the community prioritize follow-up efforts by assigning high scores to candidates that merit additional follow-up while simultaneously discounting candidates that are inconsistent with expected multimessenger signals. To demonstrate the utility of TROVE, in this work, we:
\begin{enumerate}
    \item Provide an overview of the infrastructure which includes two databases, a web application, and an API,
    \item Describe the individual factors that contribute to the calculation of the total score used for ranking candidates, 
    \item Benchmark the time taken by vetting, demonstrating that TROVE will scale with the expected alert rate during the LSST era, and, 
    \item Validate TROVE scoring with injection testing and real counterpart candidates. From using TROVE for searches with a known answer (e.g., GW\,170817/AT\,2017gfo and injection tests) we find that TROVE consistently ranks the correct answer highly, within the top decile of candidates with all injection tests.
\end{enumerate}
We also highlight a few important lessons learned through developing TROVE, takeaways for the broader community in guiding follow-up strategies, and how TROVE fits into this strategy:
\begin{enumerate}
    \item A high TROVE score indicates that the current publicly available dataset is consistent with an expected counterpart and, therefore, warrants follow-up. We emphasize that it does not necessarily mean that the candidate is the counterpart, rather that the current information does not rule it out.
    \item Scores for candidates should not be compared across different GW events. Rather, the \textit{ranking} of candidates' scores for a single given GW event should be used to inform the community which candidates are most promising.
    \item Except in exceptional cases (e.g., GW\,170817), as a community, we should \textit{not} all follow-up the \#1 ranked candidate on TROVE on a given night. Rather, we should coordinate to curate datasets on the top decile/quantile of candidates such that we rule out interlopers, build conclusive datasets for promising candidates, and increase our chances of finding the true counterpart. Moreover, follow-up strategies should be dynamic, as the highest ranked candidates which merit the most attention may evolve from one night to the next. The dynamic and real-time analyses performed by TROVE reflect this, allowing teams to change their strategy from night to night, but rely on rapid reporting of follow-up results in a machine-readable form by the community. 
    \item Given the existing use of GCN, TNS, and other public tools (e.g., Treasure Map; \citealt{wyatt_gravitational_2020}), community coordination efforts are already very impressive. However, a gap in the current communication is that we currently do not broadly inform the community when \textit{planning} targeted photometric or spectroscopic follow-up, potentially resulting in redundant follow-up efforts. TROVE can help fill this gap by acting as a place where users can both post their follow-up plans in candidate comments and curate follow-up results (redshifts and classifications).
    \item Consolidating photometry from multiple sources is essential for reliable, rapid vetting and scoring of candidate counterparts. This means that the more all-sky survey photometry that is rapidly made publicly available in a machine readable format, the more photometry will be available to TROVE, the better informed the ranked list of candidates, and the better the community will be able to prioritize follow-up. 
\end{enumerate}

Future versions of TROVE will extend beyond GW events to other potentially multimessenger and/or poorly localized astrophysical events. We currently plan to support the ranking of candidate counterparts to astrophysical high-energy neutrinos, gamma-ray bursts, and fast X-ray transients. For example, we plan to add vetting algorithms for GRB afterglows to assist the community in rapidly identifying the most likely counterpart. In addition, we plan to expand and improve our vetting algorithms in a few notable ways. First, we currently only use UV/optical/IR photometry for vetting, but plan to also include radio and X-ray information in the future. Second, we are interested in other, more advanced, and fast photometry scoring algorithms, such as the use of GPU-accelerated Bayesian analysis with machine learning emulators of more complex physical models. 

Furthermore, in its current form, the TROVE infrastructure provides rapid, real-time, automated basic vetting of all transients reported to TNS, regardless of if they are associated with a GW event. This basic vetting includes distance estimation via robust host association with $\gtrsim10$ billion possible galaxies, AGN association, variable star association, SSO association, and light curve metric estimation. All subscores and photometry metrics are publicly available to all users. TROVE is therefore relevant not only to multimessenger astrophysics but also to time-domain astronomy more broadly.

We emphasize that TROVE is intended to be a community tool. It is open source, free to use, and publicly available to anyone. The only thing we ask of users is that they agree to our rules and follow our citation/acknowledgment guide. As such, we are always open to community feedback and contributions. To get involved, please reach out to the team.

\begin{acknowledgements}
We thank Tom\'as Ahumada, Shreya Anand, Daniel Brethauer, Chris Copperwheat, Collin Christy, Jenne Driggers, Xander Hall, Mansi Kasliwal, Harsh Kumar, Tanmoy Laskar, Rafaella Margutti, and Gautham Narayan for fruitful discussions. We thank Dan Avner, Rachel Street, Joey Chatelain, and Lindy Lindstrom for helpful discussions on software development in the early stages of this project.

The TROVE team gratefully acknowledges support by the National Science Foundation under grant Nos. AST-2432037 and AST-2432036. N.F. acknowledges support from the National Science Foundation Graduate Research Fellowship Program under Grant No. DGE-2137419. N.V. gratefully acknowledges funding from the Natural Sciences and Engineering Research Council of Canada (NSERC) Postdoctoral Fellowship No. 599555. C.D.K. gratefully acknowledges support from the NSF through AST-2432037, the HST Guest Observer Program through HST-SNAP-17070 and HST-GO-17706, and from JWST Archival Research through JWST-AR-6241 and JWST-AR-5441. W.F. gratefully acknowledges support by National Science Foundation under grant Nos. AST-2206494, AST-2308182 and CAREER grant No. AST-2047919, the David and Lucile Packard Foundation and the Research Corporation for Science Advancement through Cottrell Scholar Award \#28284. K.D.A. gratefully acknowledges support from the Alfred P. Sloan Foundation. J.C.R. was supported by NASA through the NASA Hubble Fellowship grant \#HST-HF2-51587.001-A awarded by the Space Telescope Science Institute, which is operated by the Association of Universities for Research in Astronomy, Inc., for NASA, under contract NAS5-26555. M.W.C. acknowledges support from the National Science Foundation with grant numbers PHY-2117997, PHY-2409481, and OAC-2609004. W.B.H. acknowledges support from the National Science Foundation Graduate Research Fellowship Program under Grant No. 2236415. M.S. acknowledges funding from the Australian Research Council (ARC) Centre of Excellence CE230100016. K.S. acknowledges funding from the Natural Sciences and Engineering Research Council of Canada (NSERC) and the Canada Research Chairs program.

This work has made use of data from the Asteroid Terrestrial-impact Last Alert System (ATLAS) project. The Asteroid Terrestrial-impact Last Alert System (ATLAS) project is primarily funded to search for near earth asteroids through NASA grants NN12AR55G, 80NSSC18K0284, and 80NSSC18K1575; byproducts of the NEO search include images and catalogs from the survey area. This work was partially funded by Kepler/K2 grant J1944/80NSSC19K0112 and HST GO-15889, and STFC grants ST/T000198/1 and ST/S006109/1. The ATLAS science products have been made possible through the contributions of the University of Hawaii Institute for Astronomy, the Queen’s University Belfast, the Space Telescope Science Institute, the South African Astronomical Observatory, and The Millennium Institute of Astrophysics (MAS), Chile. The ZTF forced-photometry service was funded under the Heising-Simons Foundation grant
\#12540303 (PI: Graham).

This research used data obtained with the Dark Energy Spectroscopic Instrument (DESI). DESI construction and operations is managed by the Lawrence Berkeley National Laboratory. This material is based upon work supported by the U.S. Department of Energy, Office of Science, Office of High-Energy Physics, under Contract No. DE–AC02–05CH11231, and by the National Energy Research Scientific Computing Center, a DOE Office of Science User Facility under the same contract. Additional support for DESI was provided by the U.S. National Science Foundation (NSF), Division of Astronomical Sciences under Contract No. AST-0950945 to the NSF’s National Optical-Infrared Astronomy Research Laboratory; the Science and Technology Facilities Council of the United Kingdom; the Gordon and Betty Moore Foundation; the Heising-Simons Foundation; the French Alternative Energies and Atomic Energy Commission (CEA); the National Council of Humanities, Science and Technology of Mexico (CONAHCYT); the Ministry of Science and Innovation of Spain (MICINN), and by the DESI Member Institutions: www.desi.lbl.gov/collaborating-institutions. The DESI collaboration is honored to be permitted to conduct scientific research on I’oligam Du’ag (Kitt Peak), a mountain with particular significance to the Tohono O’odham Nation. Any opinions, findings, and conclusions or recommendations expressed in this material are those of the author(s) and do not necessarily reflect the views of the U.S. National Science Foundation, the U.S. Department of Energy, or any of the listed funding agencies.

The Legacy Surveys consist of three individual and complementary projects: the Dark Energy Camera Legacy Survey (DECaLS; Proposal ID \#2014B-0404; PIs: David Schlegel and Arjun Dey), the Beijing-Arizona Sky Survey (BASS; NOAO Prop. ID \#2015A-0801; PIs: Zhou Xu and Xiaohui Fan), and the Mayall z-band Legacy Survey (MzLS; Prop. ID \#2016A-0453; PI: Arjun Dey). DECaLS, BASS and MzLS together include data obtained, respectively, at the Blanco telescope, Cerro Tololo Inter-American Observatory, NSF’s NOIRLab; the Bok telescope, Steward Observatory, University of Arizona; and the Mayall telescope, Kitt Peak National Observatory, NOIRLab. Pipeline processing and analyses of the data were supported by NOIRLab and the Lawrence Berkeley National Laboratory (LBNL). The Legacy Surveys project is honored to be permitted to conduct astronomical research on I’oligam Du’ag (Kitt Peak), a mountain with particular significance to the Tohono O’odham Nation.

NOIRLab is operated by the Association of Universities for Research in Astronomy (AURA) under a cooperative agreement with the National Science Foundation. LBNL is managed by the Regents of the University of California under contract to the U.S. Department of Energy.

This project used data obtained with the Dark Energy Camera (DECam), which was constructed by the Dark Energy Survey (DES) collaboration. Funding for the DES Projects has been provided by the U.S. Department of Energy, the U.S. National Science Foundation, the Ministry of Science and Education of Spain, the Science and Technology Facilities Council of the United Kingdom, the Higher Education Funding Council for England, the National Center for Supercomputing Applications at the University of Illinois at Urbana-Champaign, the Kavli Institute of Cosmological Physics at the University of Chicago, Center for Cosmology and Astro-Particle Physics at the Ohio State University, the Mitchell Institute for Fundamental Physics and Astronomy at Texas A\&M University, Financiadora de Estudos e Projetos, Fundacao Carlos Chagas Filho de Amparo, Financiadora de Estudos e Projetos, Fundacao Carlos Chagas Filho de Amparo a Pesquisa do Estado do Rio de Janeiro, Conselho Nacional de Desenvolvimento Cientifico e Tecnologico and the Ministerio da Ciencia, Tecnologia e Inovacao, the Deutsche Forschungsgemeinschaft and the Collaborating Institutions in the Dark Energy Survey. The Collaborating Institutions are Argonne National Laboratory, the University of California at Santa Cruz, the University of Cambridge, Centro de Investigaciones Energeticas, Medioambientales y Tecnologicas-Madrid, the University of Chicago, University College London, the DES-Brazil Consortium, the University of Edinburgh, the Eidgenossische Technische Hochschule (ETH) Zurich, Fermi National Accelerator Laboratory, the University of Illinois at Urbana-Champaign, the Institut de Ciencies de l’Espai (IEEC/CSIC), the Institut de Fisica d’Altes Energies, Lawrence Berkeley National Laboratory, the Ludwig Maximilians Universitat Munchen and the associated Excellence Cluster Universe, the University of Michigan, NSF’s NOIRLab, the University of Nottingham, the Ohio State University, the University of Pennsylvania, the University of Portsmouth, SLAC National Accelerator Laboratory, Stanford University, the University of Sussex, and Texas A\&M University.

BASS is a key project of the Telescope Access Program (TAP), which has been funded by the National Astronomical Observatories of China, the Chinese Academy of Sciences (the Strategic Priority Research Program “The Emergence of Cosmological Structures” Grant \# XDB09000000), and the Special Fund for Astronomy from the Ministry of Finance. The BASS is also supported by the External Cooperation Program of Chinese Academy of Sciences (Grant \# 114A11KYSB20160057), and Chinese National Natural Science Foundation (Grant \# 12120101003, \# 11433005).

The Legacy Survey team makes use of data products from the Near-Earth Object Wide-field Infrared Survey Explorer (NEOWISE), which is a project of the Jet Propulsion Laboratory/California Institute of Technology. NEOWISE is funded by the National Aeronautics and Space Administration.

The Legacy Surveys imaging of the DESI footprint is supported by the Director, Office of Science, Office of High Energy Physics of the U.S. Department of Energy under Contract No. DE-AC02-05CH11231, by the National Energy Research Scientific Computing Center, a DOE Office of Science User Facility under the same contract; and by the U.S. National Science Foundation, Division of Astronomical Sciences under Contract No. AST-0950945 to NOAO.

The Photometric Redshifts for the Legacy Surveys (PRLS) catalog used in this paper was produced thanks to funding from the U.S. Department of Energy Office of Science, Office of High Energy Physics via grant DE-SC0007914.

This work has made use of data from the European Space Agency (ESA) mission
{\it Gaia} (\url{https://www.cosmos.esa.int/gaia}), processed by the {\it Gaia}
Data Processing and Analysis Consortium (DPAC,
\url{https://www.cosmos.esa.int/web/gaia/dpac/consortium}). Funding for the DPAC
has been provided by national institutions, in particular the institutions
participating in the {\it Gaia} Multilateral Agreement.

This research has made use of the NASA/IPAC Extragalactic Database, which is funded by the National Aeronautics and Space Administration and operated by the California Institute of Technology.

Funding for the Sloan Digital Sky Survey IV has been provided by the Alfred P. Sloan Foundation, the U.S. Department of Energy Office of Science, and the Participating Institutions. SDSS acknowledges support and resources from the Center for High-Performance Computing at the University of Utah. The SDSS web site is www.sdss4.org.

SDSS is managed by the Astrophysical Research Consortium for the Participating Institutions of the SDSS Collaboration including the Brazilian Participation Group, the Carnegie Institution for Science, Carnegie Mellon University, Center for Astrophysics | Harvard \& Smithsonian (CfA), the Chilean Participation Group, the French Participation Group, Instituto de Astrofísica de Canarias, The Johns Hopkins University, Kavli Institute for the Physics and Mathematics of the Universe (IPMU) / University of Tokyo, the Korean Participation Group, Lawrence Berkeley National Laboratory, Leibniz Institut für Astrophysik Potsdam (AIP), Max-Planck-Institut für Astronomie (MPIA Heidelberg), Max-Planck-Institut für Astrophysik (MPA Garching), Max-Planck-Institut für Extraterrestrische Physik (MPE), National Astronomical Observatories of China, New Mexico State University, New York University, University of Notre Dame, Observatório Nacional / MCTI, The Ohio State University, Pennsylvania State University, Shanghai Astronomical Observatory, United Kingdom Participation Group, Universidad Nacional Autónoma de México, University of Arizona, University of Colorado Boulder, University of Oxford, University of Portsmouth, University of Utah, University of Virginia, University of Washington, University of Wisconsin, Vanderbilt University, and Yale University.

\end{acknowledgements}

\facilities{NED, ADS, Sloan, ASAS-SN, ATLAS, Gaia, }

\software{
\texttt{antares-client} \citep{matheson_antares_2021},
Astropy \citep{astropy1, astropy2, astropy3},
\texttt{astropy-healpix} \citep{astropy3},
Astroquery \citep{ginsburg_astroquery_2019},
Beautiful Soup \citep{richardson_beautiful_2023},
\texttt{candidate\_vetting} \citep{franz_candidate_vetting_2026},
\texttt{crispy-bootstrap4} \citep{smith_crispy-bootstrap4_2022},
\texttt{dateutil} \citep{niemeyer_dateutil_2021},
Django \citep{django_software_foundation_django_2023},
\texttt{django-bootstrap4} \citep{verheul_django-bootstrap4_2021},
\texttt{django-crispy-forms} \citep{araujo_django-crispy-forms_2023},
Django Extensions \citep{trier_django_2023},
Django Filter \citep{gibson_django_2021},
\texttt{django-gravatar} \citep{waddington_django-gravatar_2020},
\texttt{django-guardian} \citep{balcerzak_django-guardian_2021},
\texttt{django-ninja} \citep{django-ninja},
Django REST Framework \citep{christie_django_2022},
\texttt{django-webpack-loader} \citep{lone_django-webpack-loader_2022},
\texttt{dustmaps} \citep{2018JOSS....3..695M},
\texttt{fastavro} \citep{tebeka_fastavro_2022},
\texttt{fundamentals} \citep{young_fundamentals_2023},
\texttt{gracedb-sdk} \citep{singer_gracedb-sdk_2022},
HEALPix Alchemy \citep{singer_healpix_2022},
\texttt{healpy} \citep{zonca_healpy_2019},
Hop Client \citep{godwin_hop_2022},
Hopskotch \citep{scimma_project_hopskotch_2023},
\texttt{ligo.skymap} \citep{singer_rapid_2016},
Apache Kafka \citep{apache_software_foundation_apache_2023},
Matplotlib \citep{hunter_matplotlib:_2007},
MOCPy \citep{baumann_cds-astro_2023},
NumPy \citep{harris_array_2020},
OTTER \citep{franz_python_2026},
Paramiko \citep{forcier_paramiko_2023},
Pillow \citep{murray_python-pillow_2023},
\texttt{plotly.py} \citep{plotly_plotly_2023},
PostgreSQL \citep{postgresql_global_development_group_postgresql_2022},
Psycopg \citep{di_gregorio_psycopg_2023},
Python-Markdown \citep{stienstra_python-markdown_2023},
Q3C \citep{koposov_q3c_2006},
Requests \citep{reitz_requests_2023},
SciPy \citep{virtanen_scipy_2020},
\texttt{setuptools} \citep{python_packaging_authority_setuptools_2023},
SQLAlchemy \citep{bayer_sqlalchemy_2012},
TOM Toolkit \citep{collom_tom_2020,lindstrom_tom_2022},
\texttt{tom-alertstreams} \citep{tom_toolkit_project_tom-alertstreams_2023},
\texttt{tom-nonlocalizedevents} \citep{tom_toolkit_project_tom_nonlocalizedevents_2023},
\texttt{tom-antares} \citep{tom-antares},
TROVE \citep{franz_tool_2026},
\texttt{trove-mpc} \citep{franz_trove-mpc_2026},
\texttt{urllib3} \citep{petrov_urllib3_2023},
\texttt{voevent-parse} \citep{staley_voevent-parse_2014},
Watchdog \citep{mangalapilly_watchdog_2023}
}

The authors declare the use of generative AI in the research process. According to the GAIDeT taxonomy (2026), the following tasks were delegated to generative artifical intelligence (GAI) tools under full human supervision: (1) Literature search and systematization, (2) Code generation, and (3) Code optimization. The GAI tools used were Claude (Opus 5.5, Sonnet 4.6 and 5.5, Haiku 5.5) and Perplexity. Responsibility for the final manuscript lies entirely with the authors. GAI tools are not listed as authors and do not bear responsibility for the final outcomes. Declaration submitted by: TROVE Developers. Additional note: All use of GAI was closely monitored and verified by a human. Perplexity is not the primary source of the literature review and was used solely to fill gaps in the citations in an advanced draft of the manuscript.

\appendix 
\section{Details of the Distance Score}\label{app:dist}
\begin{figure}
    \centering
    \includegraphics[width=\linewidth]{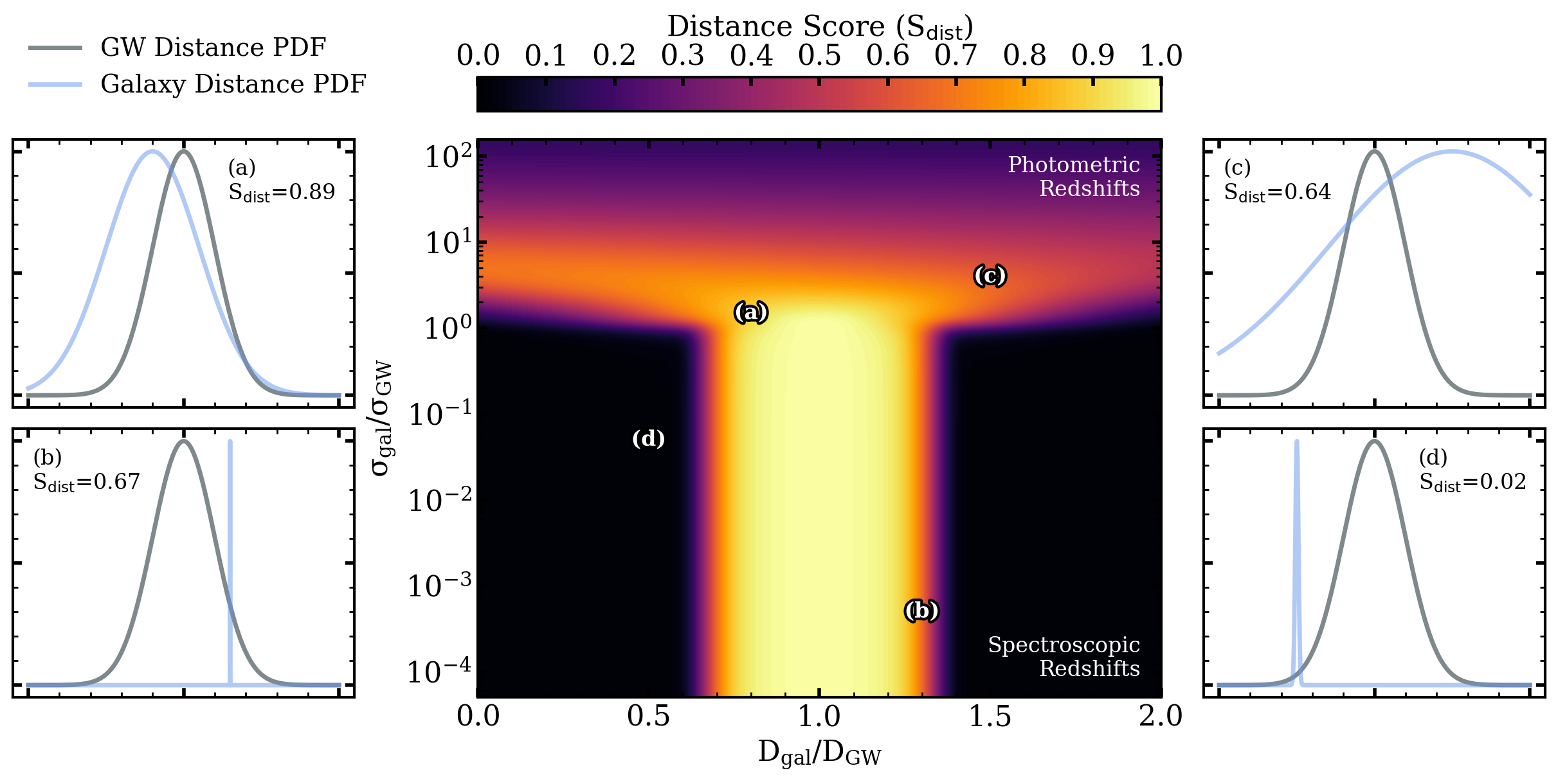}
    \caption{\textbf{Dependence of the distance score on both the distance to a galaxy and the standard deviation on this distance.} Generally, for large uncertainties (e.g., photometric redshifts), the score uses the Bhattacharyya Coefficient. For smaller uncertainties (e.g., spectroscopic redshifts), the distance score uses a smoothed tophat function.}
    \label{fig:dist-score}
\end{figure}

\noindent We begin with the following parameters:

\begin{itemize}
    \item $ \gwdist\rightarrow$ The mean distance to the gravitational wave event at the position of the candidate as given by the IGWN alerts.
    \item $\gwsig\rightarrow$ The symmetric uncertainty on $\gwdist$ reported in the IGWN alert.
    \item $\canddist \rightarrow$ The adopted distance to the candidate as the mean luminosity distance to the host galaxy with the lowest $P_{\rm cc}$ score.
    \item $\candsigpos$ and $\candsigneg \rightarrow$ The positive and negative uncertainties on $\canddist$, respectively. In the case that $\canddist$ is derived from a spectroscopic redshift or a photometric redshift with symmetric uncertainties $\candsig = \candsigpos = \candsigneg$.
\end{itemize}

Following \franz25, we define two probability distributions. First, for a given galaxy, the probability distribution is given by an asymmetric gaussian,
\begin{align}
    \mathcal{P}_{\rm gal}\left(\canddist,~\candsigeff\right) \propto \mathcal{N} \left(\canddist,~\candsigeff\right)\;,
\end{align}
where $\mathcal{N}$ indicates a normal distribution. $\candsigeff$ is the effective standard deviation of the galaxy distance probability distribution defined as a piecewise function,
\begin{align}
    \candsigeff = \begin{cases}
        \candsigpos,~D > \canddist \\
        \candsigneg,~D \leq \canddist 
    \end{cases}\;. \label{eq:candsigeff}
\end{align}
We can also write the GW distance probability distribution as a gaussian,
\begin{align}
    \mathcal{P}_{\rm GW}\left(\gwdist,~\gwsig\right) \propto \mathcal{N}\left(\gwdist,~\gwsig\right)\;.
\end{align}

\noindent We define the distance score as
\begin{align}
    \distscore = (1-w)T_s + wB_c\;.
\end{align}
We provide a visualization of how this distance score changes with the galaxy distance and distance uncertainty in \autoref{fig:dist-score}. $T_s$ and $w$ have known analytic forms, where $w$ is a weight parameter such that there is a smooth transition between the low and high uncertainty regimes. $w$ is given by,
\begin{align}
    w = \mathbb{S}\left[8\left(\frac{\overline\candsig}{\gwsig} - 1\right)\right]
\end{align}
where $\overline\candsig$ is the average of $\candsigneg$ and $\candsigpos$ and $\mathbb{S}(x) = (1+\exp(-x))^{-1}$ is the sigmoid function. This weight is defined such that the $T_s$ score is preferred when $\overline\candsig \ll \gwsig$ and $B_c$ is preferred when $\overline\candsig \gg \gwsig$, with a smooth transition between these regimes. 
In the regime where $T_s$ is relevant, $\candsig \ll 1$ and can be safely ignored. We can therefore define $T_s$ as a smoothed tophat,
\begin{align}
    T_s = 0.98\,\exp\left[{-(Au^2+Bu^8)}\right]+0.02\,\mathbb{S}\left(-u/6\right),
\end{align}
where $A\approx0.04$ and $B\approx0.01$ are parameters controlling the smoothness of the tophat, and $u=|(\canddist - \gwdist)/\gwsig|$.

In the $\candsig \gg1$ regime, the uncertainty on the galaxy distance is relevant to the probability and we can instead use the Bhattacharryya coefficient ($B_c$): 
\begin{align}
    B_c = \int_0^\infty \sqrt{\mathcal{P}_{\rm GW}\times\mathcal{P}_{\rm gal}}\,\mathrm{d}D~.\label{eq:bc1}
\end{align}
The solution to this integral is known analytically for the product of two Gaussians \citep{kashyap_perfect_2019}. However, it is unknown for a product of a gaussian and an asymmetric gaussian, as is relevant for TROVE. The solution to the integral is either (1) numerically unstable in the case of a uniform integration grid or (2) numerically stable but requires $\gtrsim 5$\,s to solve with a dynamic integration grid. We therefore must solve for an analytic form.

We first define two probability distributions. For the galaxy, the uncertainties are potentially asymmetric resulting in a piecewise asymmetric gaussian:
\begin{align}
    \mathcal{P}_{\rm gal}(\canddist,~\candsigeff) = N_{\rm gal}~\exp\left[-\frac{1}{2}\left(\frac{D - \canddist}{\candsigeff}\right)^2\right]\;,
\end{align}
where $N_{\rm gal}$ is the normalization factor for an asymmetric gaussian defined from [0, $\infty$]. $\candsigeff$ is the piecewise function defined in Equation~(\ref{eq:candsigeff}). For the GW event, we define the distance probability distribution along our line of sight to the galaxy as 
\begin{align}
    \mathcal{P}_{\rm GW}(\gwdist,~\gwsig) = N_{\rm GW}~\exp\left[-\frac{1}{2}\left(\frac{D - \gwdist}{\gwsig}\right)^2\right]\;,
\end{align}
where $N_{\rm GW}$ is the normalization factor for a normal distribution defined on the range [0, $\infty$]. The real posterior distribution for the GW luminosity distance may be asymmetric, but Open Public Alerts only report a symmetric $\sigma_{\mathrm{GW}}$ at present. 

To further complicate this analysis, the two normalization factors $N_{\rm gal}$ and $N_{\rm GW}$ do not have simple forms when normalizing over the range [0, $\infty$] (the range relevant for distances), rather than [$-\infty$, $\infty$]. Therefore, before solving Equation~(\ref{eq:bc1}), we must first derive expressions for the normalizations to ensure they are not dependent on the distance (the integration variable $D$).

\subsection{Derivation of \texorpdfstring{$N_{\rm GW}$}{N GW}}
The normalization factor $N_{\rm GW}$ is given by 
\begin{align}
    N_{\rm GW} = \left\{\int_0^\infty \exp \left[-\frac{1}{2}\left(\frac{D - \gwdist}{\gwsig}\right)^2\right]{\rm d}D\right\}^{-1}\;. \label{eq:Ngw}
\end{align}
This integral has the form of the error function, $\rm erf$, resulting in the normalization,
\begin{align}
    N_{\rm GW} = \gwsig^{-1}~\sqrt{\frac{2}{\pi}}~\left[1+{\rm erf}\left(\frac{\gwdist}{\gwsig\sqrt{2}}\right)\right]^{-1}\;.
\end{align}

\subsection{Derivation of \texorpdfstring{$N_{\rm gal}$}{N gal}}
\noindent The normalization factor $N_{\rm gal}$ is given by
\begin{align}
    N_{\rm gal} = \left\{\int_0^\infty \exp \left[-\frac{1}{2}\left(\frac{D - \canddist}{\candsigeff}\right)^2\right]{\rm d}D\right\}^{-1}\;. \label{eq:Ngal}
\end{align}
But, because of the piecewise nature of $\candsigeff$, we must split this integral into two,
\begin{align}
        N_{\rm gal} = \left\{\int_0^{\canddist} \exp \left[-\frac{1}{2}\left(\frac{D - \canddist}{\candsigneg}\right)^2\right]{\rm d}D + 
        \int_{\canddist}^\infty \exp \left[-\frac{1}{2}\left(\frac{D - \canddist}{\candsigpos}\right)^2\right]{\rm d}D\right\}^{-1}\;. \label{eq:Ngal-split}
\end{align}
We solve for both integrals in Equation~(\ref{eq:Ngal-split}) using the same method as we used to solve $N_{\rm GW}$,
\begin{align}
    N_{\rm gal} = \sqrt{\frac{2}{\pi}}\left[\candsigpos + \candsigneg~{\rm erf}\left(\frac{\canddist}{\candsigneg\sqrt{2}}\right)\right]^{-1}\;.
\end{align}

\subsection{Deriving \texorpdfstring{$B_c$}{Bc}}
\noindent Since both $N_{\rm GW}$ and $N_{\rm gal}$ are independent of $D$, we rewrite Equation (\ref{eq:bc1}) as
\begin{align}
    B_c = (N_{\rm GW}N_{\rm gal})^{1/2}~\int_0^\infty 
    \exp\left\{-\frac{1}{4} \left[ \left(\frac{D-\gwdist}{\gwsig}\right)^2 + \left(\frac{D-\canddist}{\candsigeff}\right)^2 \right] \right\}~{\rm d}D \label{eq:bc-full}
\end{align}
However, similar to Equation (\ref{eq:Ngal-split}), this integral is dependent on the piecewise definition of $\candsigeff$. We therefore define
\begin{align}
    I_{BC}^{-} &= \int_0^{\canddist} 
    \exp\left\{-\frac{1}{4} \left[ \left(\frac{D-\gwdist}{\gwsig}\right)^2 + \left(\frac{D-\canddist}{\candsigneg}\right)^2 \right] \right\}~{\rm d}D \;,~{\rm and} \label{eq:I1}\\
    I_{BC}^{+} &= \int_{\canddist}^\infty 
    \exp\left\{-\frac{1}{4} \left[ \left(\frac{D-\gwdist}{\gwsig}\right)^2 + \left(\frac{D-\canddist}{\candsigpos}\right)^2 \right] \right\}~{\rm d}D\label{eq:I2}\;,
\end{align}
such that we can rewrite Equation (\ref{eq:bc-full}) as
\begin{align}
    B_c = (N_{\rm GW}N_{\rm gal})^{1/2}(I_{BC}^{-}+I_{BC}^{+})\;. \label{eq:bc-sol}
\end{align}
Both Equations (\ref{eq:I1}) and (\ref{eq:I2}) have the same form, allowing us to solve one integral $I$ that applies to both,
\begin{align}
    I &= \int_{D_0}^{D_1} 
    \exp\left\{-\frac{1}{4} \left[ \left(\frac{D-\gwdist}{\gwsig}\right)^2 + \left(\frac{D-\canddist}{\candsig}\right)^2 \right] \right\}~{\rm d}D\;,
\end{align}
where $\candsig$ can be replaced by either $\candsigneg$ or $\candsigpos$. To simplify the exponential, we first define
\begin{align}
    a &= \left(\frac{1}{\gwsig}\right)^2 + \left(\frac{1}{\candsigeff}\right)^2 \;,\\
    b &= \frac{\gwdist}{(\gwsig)^2} + \frac{\canddist}{\left(\candsigeff\right)^2}\;,~{\rm and},\\
    c &= \left(\frac{\gwdist}{\gwsig}\right)^2 + \left(\frac{\canddist}{\candsigeff}\right)^2\;.
\end{align}
These allow us to rewrite the integral as 
\begin{align}
    I &= \int_{D_0}^{D_1}  \exp\left(aD^2 - 2Db + c\right)~{\rm d}D \;\\
    &= \exp\left[-\frac{1}{4}\left(c-\frac{b^2}{a}\right)\right] 
    \int_{D_0}^{D_1}  \exp\left[-\frac{a}{4}\left(D - \frac{b}{a}\right)^2\right]~{\rm d}D\;. \label{eq:I}
\end{align}
Integrals of this form have the known solution
\begin{align}
    \int e^{kx^2}dx = \sqrt{\frac{\pi}{4k}}{\rm erf}\left(x\sqrt{k}\right)\;.
\end{align}
We can therefore rewrite Equation (\ref{eq:I}) as
\begin{align}
    I = \left.\sqrt{\frac{\pi}{a}}\exp\left[-\frac{1}{4}\left(c-\frac{b^2}{a}\right)\right] 
    {\rm erf}\left[\frac{\sqrt{a}}{2}\left(D-\frac{b}{a}\right)\right] \right\vert^{D_1}_{D_0}\;\label{eq:Isol}\;,
\end{align}
allowing us to write Equations (\ref{eq:I1}) and (\ref{eq:I2}) as,
\begin{align}
    I_{BC}^{-} &= \sqrt{\frac{\pi}{a}}\exp\left[-\frac{1}{4}\left(c-\frac{b^2}{a}\right)\right] \label{eq:Ineg-sol}\left\{{\rm erf\left[\frac{\sqrt{a^{-}}}{2}\left(\canddist-\frac{b^-}{a^-}\right)\right] - {\rm erf}\left(-\frac{b^-}{2\sqrt{a^-}}\right)}\right\}\;, \\
    I_{BC}^+ &= \sqrt{\frac{\pi}{a}}\exp\left[-\frac{1}{4}\left(c-\frac{b^2}{a}\right)\right] \label{eq:Ipos-sol} {\rm erfc\left[\frac{\sqrt{a^{+}}}{2}\left(\canddist-\frac{b^+}{a^+}\right)\right]}\;,
\end{align}
and erfc is the complement to the error function: $1-{\rm erf}(z)$. The superscripts on $a$, $b$, and $c$ indicate whether the positive or negative error on the asymmetric gaussian should be used in the calculation. By substituting Equations (\ref{eq:Ineg-sol}) and (\ref{eq:Ipos-sol}) into (\ref{eq:bc-sol}) we come to an analytic and numerically stable form for $B_c$. 

\bibliographystyle{aasjournalv7}
\bibliography{main,zotero,catalogs}

\end{document}